\documentclass{aa}
\usepackage{linenoaa}
\usepackage{graphicx}
\usepackage{txfonts}
\usepackage{graphicx}
\usepackage{txfonts}
\usepackage{graphicx}
\usepackage{lscape}
\usepackage{needspace}
\usepackage{placeins}
\usepackage{supertabular}
\usepackage{caption}
\usepackage[colorlinks=true, linkcolor=blue, citecolor=blue, filecolor=blue, urlcolor=blue]{hyperref}
\usepackage[version=3]{mhchem}
\usepackage{xcolor}
\usepackage{lscape}
\usepackage{ulem}
\usepackage{mhchem}
\usepackage{longtable}
\usepackage{caption}
\usepackage{booktabs}
\usepackage{hyperref}
\usepackage{array}
\usepackage[figuresright]{rotating}
\usepackage{mathtools}
\usepackage{float}
\usepackage{csquotes}
\begin{document}

   \title{A search for aluminum monofluoride towards asymptotic giant branch stars}
   \author{P. Gorai
          \inst{1,2,3}\fnmsep\thanks{Corresponding author: prasanta.astro@gmail.com}
          \and
           M. Saberi\inst{1,2} 
         }

   \institute{Rosseland Centre for Solar Physics, University of Oslo, PO Box 1029 Blindern, 0315, Oslo, Norway
              \and
              Institute of Theoretical Astrophysics, University of Oslo, PO Box 1029 Blindern, 0315, Oslo, Norway
              \and
              Universität Heidelberg, Zentrum für Astronomie, Institut für Theoretische Astrophysik, Albert-Ueberle-Str. 2, 69120 Heidelberg, Germany
              \email{prasanta.astro@gmail.com}}

   \date{Dec 2026, Accepted}

\abstract
    {Fluorine (F) is believed to be produced through stellar nucleosynthesis in several astrophysical sites. However, the relative contribution of various sites to the Galactic F budget remains uncertain. Measurements of F-bearing molecules in stellar environments are therefore important for constraining the origin and chemical evolution of fluorine.}
    {We investigate aluminum monofluoride (AlF), a major gas-phase carrier of fluorine in circumstellar envelopes, toward five AGB stars: one S-type, one M-type, and three C-type stars, selected as potential sites of fluorine enrichment.}
    {Molecular lines were identified using CASSIS. Excitation temperatures, column densities, and fractional abundances were estimated using rotational-diagram analysis where multiple transitions were available and Markov chain Monte Carlo fitting assuming local thermodynamic equilibrium (LTE) for the remaining species. We also applied non-LTE radiative transfer model to estimate the AlF fractional abundance in $\chi$~Cyg.}
    {AlF is detected only toward the S-type AGB star $\chi$~Cyg, with three rotational transitions identified in the ALMA ACA data. Rotational-diagram analysis yields an excitation temperature of $T_{\rm ex}=22\pm5$~K and an AlF column density of $N_{\rm AlF}=(6.4\pm2.55)\times10^{12}$~cm$^{-2}$, corresponding to a beam-averaged fractional abundance of $X_{\rm AlF/H_2}\sim1.14\times10^{-8}$. The best-fit non-LTE model yields an initial fractional abundance of $f_0=9.0\times10^{-9}$ and an $e$-folding radius of $r_{\rm e}=6.0\times10^{15}$~cm.
    No AlF emission is detected toward T~Ari, UU~Aur, V460~Cyg, or WZ~Cas above the $3\sigma$ sensitivity limits. Several silicon-, sulfur-, carbon-, and phosphorus-bearing species and their isotopologues are also detected toward $\chi$~Cyg, with excitation temperatures of approximately 19--71~K.}
    {The low AlF excitation temperature toward $\chi$~Cyg may reflect the limited range of low-excitation transitions observed. Since the emission is unresolved at the $\sim5\arcsec$ ACA resolution, the derived column density and abundance may be affected by beam dilution. Non-detections toward the other targets do not necessarily indicate low fluorine abundances, as compact AlF emission near the star may be strongly beam diluted, particularly in the IRAM~30 m observations. Higher spatial-resolution and more sensitive observations covering higher-$J$ transitions are needed to better constrain the abundance and spatial distribution of AlF in AGB circumstellar envelopes.}


   \maketitle
\nolinenumbers
   
\section{Introduction}

The cosmic origin of the element fluorine (F) is still unknown \citep[e.g.][]{Ryde2020,Grisoni2020}. The reason for this lack of understanding is mainly the small number of observations that have been done to measure the abundance of F-bearing species due to low sensitivity, spectral coverage and spectral resolution of the previous observations \citep[e.g.][]{Ziurys94,saberi2022}. Theoretical models offer several scenarios to explain the Galactic F production sites: (i) He-burning shell flashes in the asymptotic giant branch (AGB) stars with initial mass \mbox{$\sim$2--4} $M_{\odot}$; (ii) neutrino processes occurring during supernova explosions; (iii) mergers between helium and carbon-oxygen white dwarfs; (iv) He-burning in Wolf-Rayet (WR) stars; and (v) rapidly rotating massive stars \citep[e.g.,][]{Abia15,Ryde2020,Woosley95,Meynet00,Karakas10,Longland11,Jonsson17,Womack2023}. A detailed overview of the F production sites and their role on the galactic chemical evolution can be found in \cite{Grisoni2020} and references therein. F production by Wolf–Rayet stars appears to be essential for reproducing the newly observed [F/O] versus [O/H] trend in the solar neighbourhood \citep{Spitoni18}.  While the $\nu$-process dominates at early times (i.e. at low metallicity) through core-collapse of supernovae \citep{woosley1988supernova}, the present-day F abundance is thought to originate primarily from AGB stars. The relative contributions of these nucleosynthetic sites need to be constrained by observations \citep{Olive19, saberi2022}.

AGB stars are rich in molecular gas and are therefore among the most favorable sources for detecting F-bearing molecules. Chemical models predict that most F in stellar outflows is mainly locked in HF and AlF \citep[e.g.][]{Agundez12}. Most studies aimed at understanding the origin of F have focused on the detection of HF in the infrared. However, the estimated HF abundances remain uncertain because the lines are blended with telluric features \citep[e.g.][]{Abia09, Abia10}.

A tentative detection of rotational transitions of AlF at mm wavelengths was first reported towards the C-type AGB star IRC+10216 by \cite{Cernicharo1987}, confirmed by \cite{Ziurys94} and later by \cite{Agundez12}. 

More recently, \citet{saberi2022} reported detection of multiple AlF lines in a sample of five M-type AGB stars, $o$~Ceti, R~Leo, R~Dor, W~Hya, and IK~Tau. They estimated fractional abundances of AlF to be in the range of $\sim(0.1$–$4)\times10^{-8}$ across these sources. Their measured abundances are in good agreement with the chemical model of \cite{Agundez2020}. 
All the M-type sources with the AlF detection analysed by \citep{saberi2022} are low-mass AGB stars (M $< 2 M_{\odot}$) and are believed to have solar metallicity ($Z \approx 0.02$) and the reported AlF fractional abundances in these targets are therefore in good agreement with the solar abundance of $\rm F/H_2 \sim(5\pm2)\times10^{-8}$ reported by \citep{Asplund21} and also stellar yield models and chemical models of AGB stars \citep[e.g.][]{Karakas2008}. AlF is then detected toward six more sources, including four M-type stars, GY~Aql, IRC+10011, IRC-10529, U~Her, and two red supergiant stars AH~Sco and VX~Sgr, as part of ATOMIUM \citep{Wallstrom2024}. They also found that CS and AlF are strongly correlated in the five sources for which $^{13}$CS was also detected.

Stellar yield models indicate that the efficiency of F nucleosynthesis is highly dependent on stellar mass and metallicity \citep{Lugaro04,Karakas10}. For stars with solar metallicity, the highest fluorine production is predicted to occur in stars with masses in the range $M = 2$--$4\,M_\odot$ \citep{Karakas2008,Karakas10}. Therefore, observations of AlF toward a larger sample of AGB stars with stellar masses of $2$--$4\,M_\odot$ that are believed to have enhanced F abundances can help to constrain the role of AGB stars on the F budget and check the accuracy of the stellar yield models.

In this paper, we investigate the presence of AlF toward a sample of five AGB stars that are either believed to have initial masses of $2$--$4,M_\odot$ or have unknown initial masses but have previously been reported to exhibit HF overabundances.

The paper is organized as follows: Section \ref{sec:2} describes the targets, observations, and data analysis. Section \ref{sec:3} presents the results of this work, and Section \ref{sec:4} summarizes the discussions. Finally, the conclusion is provided in Section \ref{sec:5}. Additional molecular detections and selected molecular and isotopologue ratios are presented in Appendix~\ref{app:additional}.

\section{Observations and data analysis \label{sec:2}}

\begin{table*}[tbhp!]
\begin{center}
\setlength{\tabcolsep}{5.5pt}
\caption[]{\small{Selected AGB stars that are expected to produce F from stellar yield models efficiently. \label{tab:source}}}
\begin{tabular}{llclllll}
\hline \noalign {\smallskip}
Star & Type &RA, Dec&$\log(\epsilon_{\rm F})$& Mass-loss & D$^{a}$ & $V_{\rm LSR}$ & $V_{\rm exp}$ \\
& &(J2000)& (J2000) & ($M_{\odot}\ yr^{-1}$) & [pc] & $ (km\ s^{-1})$ & $(km\ s^{-1})$\\ 
\hline
$\chi$ Cyg &S&$19^{\mathrm h}50^{\mathrm m}33.88^{\mathrm s},\; +32^\circ54'49.76''$
&& $6.0\times10^{-7}$ &180& $+9.0$&$8.3$\\
T Ari & M &$02^{\mathrm h}48^{\mathrm m}19.71^{\mathrm s},\; +17^\circ30'33.38''$
& &$4.1\times10^{-6}$&310&$-1.2$&$2.5$\\
WZ Cas&C&$00^{\mathrm h}01^{\mathrm m}15.85^{\mathrm s},\; +60^\circ21'19.02''$
&5.31&$6.5\times10^{-9}$ &290&$-34.0$&$2.0$\\
UU Aur&C&$06^{\mathrm h}36^{\mathrm m}32.83^{\mathrm s},\; +38^\circ26'43.81''$
&4.55& $2.4\times10^{-7}$&306&$+7.0$&$13.0$\\
V460 Cyg&C&$21^{\mathrm h}42^{\mathrm m}01.08^{\mathrm s},\; +35^\circ30'36.71''$
&4.47 &$1.8\times10^{-7}$ &230&$+27.0$&$13.0$\\
\hline 
\end{tabular}\\
{Note- $^{a}$. Distances are taken from \citep{Andriantsaralaza2022}. log($\epsilon_{F}$) are taken from \cite{Abia10} and \cite{Abia15}. The abundances are reported using the usual definition:
$\log \epsilon(X) = 12 + \log_{10}\left({N_X}/{N_H}\right)$, where $(X/H)$ is the abundance of element $X$ by number, and by definition, $\log \epsilon(\mathrm{H}) = 12$. The log($\epsilon_{F}$) of Sun is 4.40. Mass-loss, V$_{LSR}$ and V$_{exp}$ are taken from \cite{Nutte2017}, \cite{Olofsson2002}, \cite{Alharbi2019}, \cite{Schoier2013}, and \cite{Schoier2001}}
\end{center}
\end{table*}

\subsection{Sources}

The observations were conducted towards one S-type ($\chi$ Cyg), one M-type (T Ari), and three C-type (WZ Cas, UU Aur, V460 Cyg) AGB stars as listed in Table \ref{tab:source}. 
The determination of the initial masses of AGB stars is subject to considerable uncertainty. These masses are often estimated from the $\mathrm{^{17}O/^{18}O}$ ratio. For $\chi$~Cyg, an initial mass of $1.8$--$4.6\,M_\odot$ was derived by \citet{DeNutte17}. T~Ari has a highly uncertain $\mathrm{^{17}O/^{18}O}$ ratio of $\sim 0.99 \pm 0.62$ reported by \citet{Hinkle16}, which corresponds to an estimated initial mass of $1.5$--$2.0\,M_\odot$ according to \citet{DeNutte17}. UU~Aur was estimated by \citet{DiCriscienzo2016} to have an initial mass of $1.5$--$3\,M_\odot$. For V460~Cyg, only indirect evidence is available, suggesting that it belongs to the low-mass AGB regime with an initial mass of roughly $1$--$3\,M_\odot$ \citep{Abia2017}. For WZ~Cas, a mass of about $2$--$3\,M_\odot$ is suggested, although no precise initial-mass determination is available \citep{Abia2000}. These three carbon-rich AGB stars have been reported to exhibit F enhancements relative to the solar F abundance \citep{Abia10, Abia15} , as listed in Table \ref{tab:source}, which motivated their inclusion in our sample.
Of these sources, only $\chi$ Cyg and T Ari were accessible to ALMA. The remaining three are northern-sky targets and were therefore observed with the IRAM 30 m telescope.

\subsection{ALMA observations}
We used  Atacama Large Millimeter/submillimeter Array (ALMA)  Band 6 and 7 observations with the ACA (2021.2.00147.S, PI: M. Saberi) configuration for two sources, $\chi$ Cyg and T Ari. Notably, we used an angular resolution of $\sim$5" for both sources. 
 
Table~\ref{tab:obs-summary} provides a summary of the observations, which includes information about ALMA Band, configuration, no. of antennas, observation date, angular resolution, maximum recoverable scale (MRS), field of view (FOV), sensitivity, and spectral resolution.

\subsection{IRAM 30m observations}
Spectral line surveys at three different tunings with E090 and E150 Bands towards three C-type AGB stars, UU Aur, WZ Cas, and V460 Cyg, have been carried out using the IRAM 30m telescope (project code: 065-24, PI: P. Gorai). Observations were carried out from 17$^{th}$ to the 21$^{st}$  of October 2024 in average winter conditions (a median value of 3-4 mm water vapor). We used the EMIR (Eight Mixer Receiver) heterodyne receivers E090 and E150, tuned to 98.92024 GHz, 131.89159 GHz, and 164.8677 GHz in LI to cover three different trans frequencies of AlF and frequency coverage $\sim$ 92.2-100.3 GHz, 108.70-116.80 GHz, 126.10-134.20 GHz, and 162.56-170.66 GHz. All observations were conducted using the Fast Fourier Transform Spectrometer (FTS200) backend with a fixed channel resolution of 200 kHz. The IRAM 30\,m telescope has a half-power beam width of approximately $25''$ at $98.92024\,\mathrm{GHz}$, $19''$ at $131.89159\,\mathrm{GHz}$, and $15''$ at $164.8677\,\mathrm{GHz}$. The corresponding obtained rms noise levels in the spectra are $\sim 3\,\mathrm{mK}$ at $98.92024\,\mathrm{GHz}$, $\sim 5\,\mathrm{mK}$ at $131.89159\,\mathrm{GHz}$, and $\sim 7\,\mathrm{mK}$ at $164.8677\,\mathrm{GHz}$.
 
For the line calibration, we used G034.40+00.23. Using the corresponding forward efficiency (F$_{eff}$) and a main beam efficiency (B$_{eff}$) at individual frequencies\footnote{\url{https://publicwiki.iram.es/Iram30mEfficiencies}}, we converted the observed data from antenna temperature (T$_{A}$) to main beam temperature $\rm{T_{mb}}$ =( F$_{eff}$/B$_{eff}$)$\times$T$_{A}$. Data reduction and combination of observations from different days for various sources were performed using the GILDAS software. We then used CASSIS mainly for line identification and further analysis \citep{vast15}.

\begin{table*}

\caption{Observation summary of ALMA observations\label{tab:obs-summary}}
\centering{
\begin{tabular}{|cp{1cm}cccccccc|}
\hline
Source &ALMA  &Configuration & No. of &Obs. Date & Ang. res.  & MRS &{FOV}& {Sensitivity}&Spec. Resolution\\
&Band&&Antennas&&{ (arcsec)}&(arcsec)&{(arcsec)}&(mJy/beam)&kHz {(km s$^{-1}$)}\\
\hline 
$\chi$ Cyg &6&ACA&9&12-05-22&6.16&30.578&{39.185}&{ 1.79}&976.56 ($\sim$1.2)\\
$\chi$ Cyg &6&ACA&9&23-07-22&5.09&30.009&{34.50}&{ 1.79}&976.56 ($\sim$1.2)\\
$\chi$ Cyg &7&ACA&9&16-08-22&6.49&36.310&{44.79}&{ 1.79}&1128.91 ($\sim$1.2)\\
T Ari&6&ACA&{ 9}&24-07-22&4.57&26.347&{34.50}&{ 1.35}&976.56 ($\sim$1.2)\\
T Ari&6&ACA&{ 9}&14-09-22&5.21&28.709&{39.18}&{ 1.35}&976.56($\sim$1.2)\\
\hline 
\end{tabular}}
\end{table*}

\subsection{Line identification}
The line identification of all the observed species for all sources was carried out using CASSIS \footnote{\url{http://cassis.irap.omp.eu}} software together with the Cologne Database for Molecular Spectroscopy \citep[CDMS,][]{mull01,mull05}\footnote{\url{https://www.astro.uni-koeln.de/cdms}} and Jet Propulsion Laboratory \cite[JPL,][]{pick98}\footnote{\url{http://spec.jpl.nasa.gov}} databases. First, we apply a cut based on the rms noise; for both IRAM 30m and ALMA spectra, we considered the spectral profiles which are above 3$\sigma$, where $\sigma$ is the rms noise. To firmly identify a molecular transition corresponding to the observed spectra, we checked line blending, $\rm{V_{LSR}}$ velocity shift, upper state energy ($\rm{E_{up}}$), and Einstein coefficient (A$_{ij}$) of different nearby transitions. Based on these criteria, we chose a few specific transitions that correspond to a particular spectral peak. Finally, to firmly assign a molecular species to the observed spectral feature, we used the Local Thermodynamic Equilibrium (LTE) model and checked whether the synthetic spectrum of a particular species could reproduce the observed profile. 
Table \ref{tab:lines} lists all species detected across the observed sources, including 14 species (including isotopologues) identified in the ALMA spectra of $\chi$ Cyg, which is the only source showing AlF emission.

\subsection{Excitation analysis \label{sec:mcmc}}
To estimate the column density and excitation temperature simultaneously, we use either the rotation diagram approach or Markov chain Monte Carlo (MCMC) fitting. For species detected with more than two transitions, we apply the rotation diagram, and for all other species, we apply MCMC fitting. 

\subsubsection{Rotation diagram analysis}
In $\chi$ Cyg, we detect multiple transitions for AlF. Therefore, we use rotation diagram analysis for AlF to estimate its excitation temperature and column density. Assuming the observed transitions of these species are optically thin and are in LTE, we performed rotation diagram analysis. We used the prescription given in \cite{Gorai2025}.

\begin{table*}
\centering
\caption{List of observed transitions towards $\chi$~Cyg, T Ari, UU Aur, V460 Cyg, and WZ Cas \label{tab:lines}}
\begin{tabular}{|c|c|c|c|c|c|}
\hline
Species & QNs & Frequency (MHz) & $\log_{10}(A_{ij})$ (s$^{-1}$) & $E_{\rm up}$ (K) & $S_{ij}\mu^{2}$ (D$^2$) \\
\hline
\multicolumn{6}{|c|}{$\chi$ Cyg} \\
\hline
$^{29}$SiO   & 5--4                          & 214385.76 & -3.30 & 30.87 & 48.00 \\
SO           & $5_{5}-4_{4}$                 & 215220.65 & -3.92 & 44.10 & 11.31 \\
SiO          & 5--4                          & 217104.92 & -3.28 & 31.26 & 47.99 \\
$^{13}$CN    & N=2--1, J=5/2--3/2            & 217467.15 & -4.00 & 15.68 & 7.57  \\
SiS          & 12--11                        & 217817.66 & -3.76 & 67.95 & 36.12 \\
CO   & 2--1                                  & 230538.00 & -6.16 & 16.60 & 0.024 \\
AlF          & J=7--6          & 230793.89 & -3.85 & 44.31 & 11.79 \\
$^{13}$CS    & J=5--4, F=9/2--7/2            & 231220.67 & -3.61 & 33.29 & 17.04 \\
SiO          & 6--5                          & 260518.01 & -3.04 & 43.76 & 57.60 \\
AlF          & J=8--7         & 263749.35 & -3.66 & 56.97 & 14.26 \\
SiC$_2$      & $10_{2,8}-9_{2,7}$            & 247529.11 & -3.33 & 72.12 & 55.07 \\
PN           & J=6--5, F=5--4                & 281914.13 & -3.06 & 47.36 & 37.05 \\
PN           & J=6--5, F=6--5                & 281914.13 & -3.05 & 47.36 & 44.02 \\
PN           & J=6--5, F=7--6                & 281914.13 & -3.04 & 47.36 & 52.24 \\
Si$^{18}$O   & 7--6                          & 282434.73 & -2.93 & 54.22 & 67.19 \\
PO           & J=13/2--11/2, $\Omega$=1/2, F=7--6, l=e & 283586.82 & -3.91 & 50.26 & 6.92 \\
PO           & J=13/2--11/2, $\Omega$=1/2, F=6--5, l=e & 283593.17 & -3.92 & 50.28 & 5.92 \\
PO           & J=13/2--11/2, $\Omega$=1/2, F=7--6, l=f & 283777.59 & -3.91 & 50.34 & 6.92 \\
PO           & J=13/2--11/2, $\Omega$=1/2, F=6--5, l=f & 283785.40 & -3.92 & 50.32 & 5.92 \\
CS           & 6--5                          & 293912.09 & -3.28 & 49.37 & 22.93 \\
SO           & $7_{6}-6_{5}$                 & 261843.68 & -3.63 & 47.55 & 16.70 \\
$^{30}$SiO   & 7--6                          & 296575.74 & -2.87 & 56.94 & 67.18 \\
AlF          & J=9--8       & 296698.87 & -3.50 & 71.21 & 16.71 \\
\hline
\multicolumn{6}{|c|}{T Ari} \\
\hline
Si$^{18}$O   & 7--6                          & 282434.73 & -2.93 & 54.22 & 67.19 \\
SiO          & 6--5                          & 260518.01 & -3.04 & 43.76 & 57.60 \\
SO           & $7_{6}-6_{5}$                 & 261843.68 & -3.63 & 47.55 & 16.70 \\
$^{30}$SiO   & 7--6                          & 296575.74 & -2.87 & 56.94 & 67.18 \\
\hline
\multicolumn{6}{|c|}{UU Aur} \\
\hline
$^{12}$CO    & 1--0      & 115271.20 & -7.14 & 5.53  & 0.012  \\
$^{13}$CO    & 1--0      & 110201.37 & -7.13 & 5.29  & 0.016  \\
CN & N= 1-0, J=3/2-1/2, F=5/2-3/2&113490.97&-3.27&5.45&4.20\\
CN &N= 1-0, J=1/2-1/2, F=3/2-3/2 & 113191.27&-3.69&5.43&1.58\\
\hline
\multicolumn{6}{|c|}{V460 Cyg} \\
\hline
$^{12}$CO    & 1--0      & 115271.20 & -7.14 & 5.53  & 0.012  \\
$^{13}$CO    & 1--0      & 110201.37 & -7.13 & 5.29  & 0.016  \\
\hline
\multicolumn{6}{|c|}{WZ Cas} \\
\hline
$^{12}$CO    & 1--0      & 115271.20 & -7.14 & 5.53  & 0.012  \\
$^{13}$CO    & 1--0      & 110201.37 & -7.13 & 5.29  & 0.016  \\
\hline
\end{tabular}\\
Note - $\chi$~Cyg and T Ari were observed with ALMA ACA.  UU Aur, V460 Cyg, and WZ Cas were observed with IRAM 30m.
\end{table*}

\subsubsection{Markov chain Monte Carlo (MCMC) fitting}
MCMC fitting was employed to fit the observed line profiles of different transitions toward a $\chi$ Cyg. For fitting,  we assume that the excitation temperature is equivalent to the gas temperature under LTE conditions. We used the Python scripting interface in CASSIS to determine the best-fit physical parameters of all detected transitions and generate synthetic profiles. We varied input parameters such as excitation temperature, line width, and column density while keeping the emission regions of the observed transitions and V$_{LSR}$ fixed (see Table \ref{tab:source}). After applying the LTE approximation using the MCMC approach, we extracted the best-fit physical parameters such as column density and excitation temperature.

\subsubsection{Radiative transfer model}
\label{sec:rt_model}

We model AlF molecular emission from the CSE of $\chi$~Cygni using a one-dimensional, spherically symmetric radiative-transfer
model based on the Accelerated Lambda Iteration (ALI) method \citep{Rybicki1991}. The CSE was divided into 30 concentric spherical shells, extending from an inner radius of $R_{\rm in}=2.0\times10^{14}$~cm to an outer radius of $R_{\rm out}=3R_{\rm e}$, where $R_{\rm e}$ is the e-folding radius of the molecular abundance distribution. To investigate the dependence of the modelled line emission on the molecular
abundance distribution, we explored six values of $R_{\rm e}$, ranging from $5.0\times10^{15}$ to $3.0\times10^{16}$~cm,
and eight values of the initial fractional abundance, $f_0$,
ranging from $1.0\times10^{-9}$ to $2.0\times10^{-8}$.
This resulted in a total of 48 models,
corresponding to all possible combinations of the two parameters 
The stellar radiation field is
characterized by a stellar effective temperature of $T_\star=2600$~K and
a luminosity of $L_\star=8000\,L_\odot$ \citep{Schoier2011}.

The radial velocity field is described by an accelerating wind prescription,
\begin{equation}
V(r) =
V_{\rm min} +
\left(V_{\infty}-V_{\rm min}\right)
\left(1-\frac{R_{\rm in}}{r}\right)^\alpha ,
\label{eq:velocity}
\end{equation}
where $V_{\infty}$ is the terminal expansion velocity, $V_{\rm min}$ is the velocity at the inner boundary, and $\alpha$ controls the rate of acceleration. We adopt $V_{\infty}=8.5$~km~s$^{-1}$, $V_{\rm min}=3.0$~km~s$^{-1}$, and $\alpha=0.95$ \citep{Schoier2011}. Thus, the velocity increases from $3.0$~km~s$^{-1}$ at $R_{\rm in}$ and gradually approaches the terminal velocity of $8.5$~km~s$^{-1}$ toward the outer CSE.

Assuming a spherically symmetric wind, the molecular hydrogen density is determined from mass conservation.
The H$_2$ number density is calculated from the adopted mass-loss rate and radial expansion velocity according to the prescription implemented
in the ALI code,
\begin{equation}
n_{\mathrm{H_2}}(r) \propto
\left(r\right)^{-2}
\frac{\dot{M}}{v(r)},
\label{eq:h2_density}
\end{equation}
where v(r) is the radial velocity of the gas at distance r from the star.
Consequently, the density decreases approximately as $r^{-2}$ in the
outer envelope, where the expansion velocity has reached its terminal
value.

The kinetic temperature is prescribed by a radial power-law distribution,
\begin{equation}
T_{\rm kin}(r) =
T_0
\left(\frac{r}{r_0}\right)^{-p},
\label{eq:tkin}
\end{equation}
with $T_0=250$~K at $r_0=10^{15}$~cm and $p=1.0$. The radial abundance distribution of AlF is assumed to follow a
Gaussian profile,

\begin{figure*}[hbtp!]
    \centering
    \includegraphics[width=\textwidth]{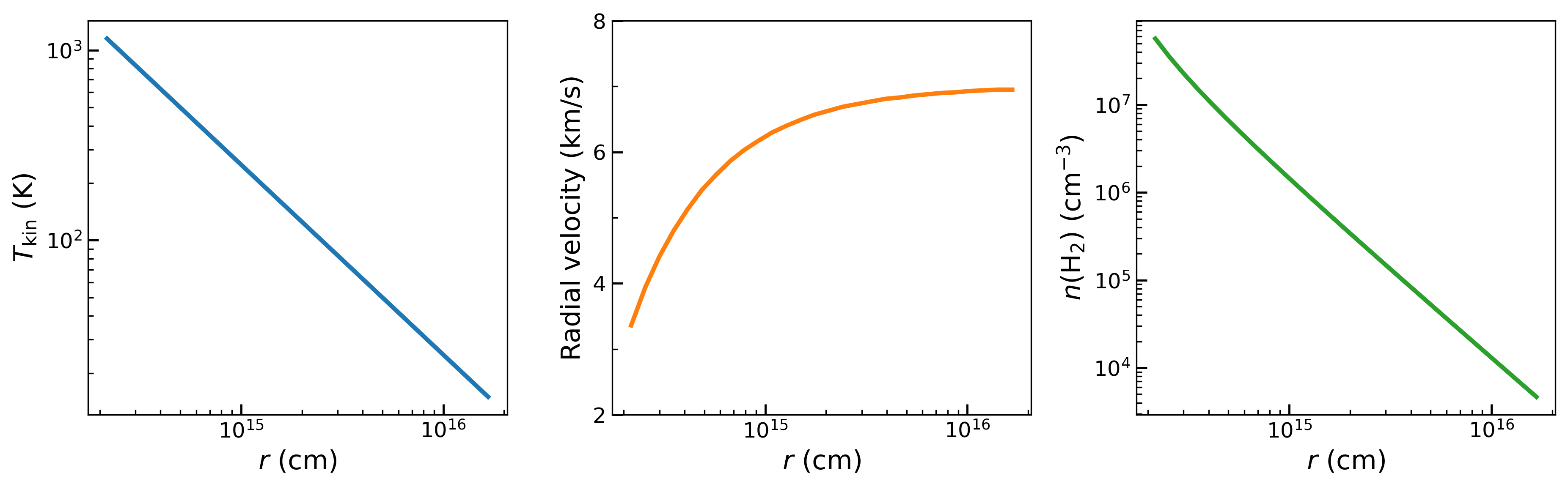}
     \caption{Radial variation of the kinetic temperature, radial velocity, and H$_2$ number density for the NLTE best-fit model.}
    \label{fig:phy-rt}
\end{figure*}

\begin{equation}
f(r) = f_0
\exp\left[-\left(\frac{r}{r_{\rm e}}\right)^2\right],
\label{eq:alf_abundance}
\end{equation}
where $f_0$ is the peak fractional abundance of AlF relative to
H$_2$, and $r_{\rm e}$ is the radius where the AlF abundance drops to the $1/e$ of its initial value.

A microturbulent velocity of $V_{\rm turb}=1.5$~km~s$^{-1}$ is adopted throughout the envelope. Dust emission and absorption are included using the wavelength-dependent amorphous-carbon dust opacity distribution specified by the adopted opacity file, with an opacity scaling factor of unity. The dust optical depth is set to $\tau_{\rm dust}=0.1$ at
$10\,\mu$m. The cosmic microwave background is included as an external background radiation field with $T_{\rm bg}=2.735$~K. Figure \ref{fig:phy-rt} shows temperature, radial velocity and gas density profiles with radial extension, which are further used in our radiative transfer models.

The statistical-equilibrium equations are solved simultaneously with the radiative-transfer equation to determine the populations of the AlF rotational levels throughout the CSE. Both radiative and collisional processes are included, using the available AlF--$\mathrm{H_2}$ collisional rate coefficients \citep{Gotoum2012}. However, the rate coefficients provided by \citep{Gotoum2012} were up to 70 K. Hence, we extrapolated the coefficients up to 2000 K. The converged level populations are then used to calculate the emergent AlF line profiles. The results of the NLTE analysis are presented in Sect. \ref{sec:3.1}.

\section{Results \label{sec:3}}

\subsection{AlF detection toward $\chi$ Cyg}
\label{sec:3.1}

\begin{figure*}[h!]
    \centering
    \includegraphics[width=\textwidth]{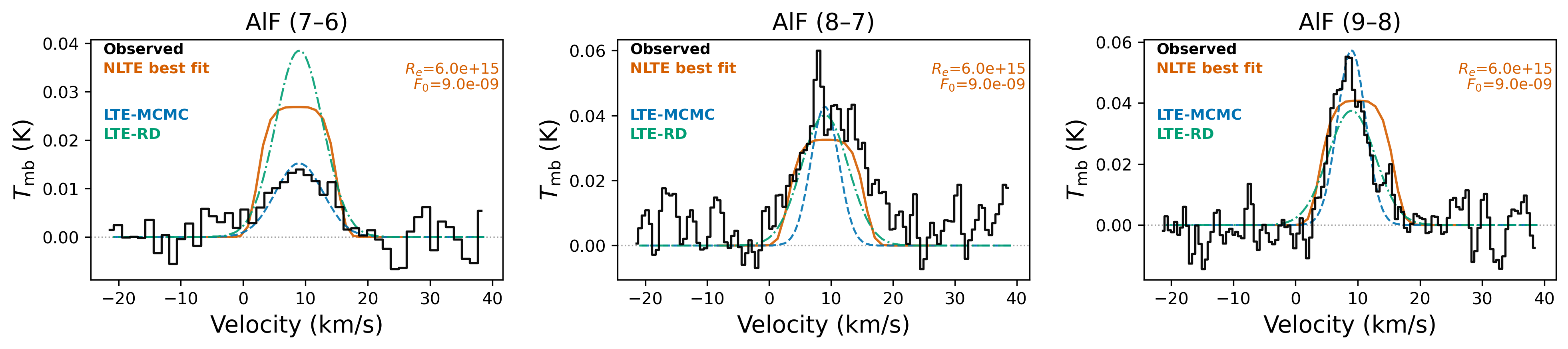}
    \caption{The figure displays observed and modeled spectra of the detected species with a radiative transfer code. The black line represents the observed spectra, the green line represents synthetic LTE spectra obtained using derived parameters from RD, the blue line depicts the LTE synthetic spectra obtained using MCMC (see text in Sec. \ref{sec:alf-lte}), and the orange line represents the non-LTE modeled spectra.}
    \label{fig:alf}
\end{figure*}

We have detected three rotational transitions of AlF towards $\chi$~Cyg (see Table~\ref{tab:lines}). The spectra of these transitions, along with their corresponding synthetic profiles, are presented in Fig.~\ref{fig:alf}. 

Previously, detection of the J=7–6 transition, also present in our ALMA ACA dataset, was reported toward $\chi$~Cyg based on NOEMA millimeter observations \citep{Hoai2024}. Our measured flux for this line agrees with the ALMA data and appears consistent with the NOEMA observations. 
This agreement suggests that significant flux loss in the ACA observations is unlikely and is consistent with a relatively compact AlF emission region.

\subsection{H$_2$ column density estimation}
\label{sec:h2-colden}

To estimate the fractional abundance of AlF ($n_{\rm AlF/H_2}$), we need to estimate the H$_2$ column density in the region where AlF is emitting. We used three methods to estimate the $N(\mathrm{H_2})$ column density. First, we  calculated the beam-averaged column density assuming the emission uniformly fills 
the beam; second, we determined the beam-averaged column density by assuming the  AlF emission is confined within a radius of $22\,R_*$; and finally, we 
derived it from the $N(\mathrm{CO})$ column density using the fractional abundance  of CO.

The beam-averaged H$_2$ column density can be obtained by integrating the gas density along the line of sight and averaging over a circular beam of radius $R_\mathrm{beam}$. For an $r^{-2}$ density distribution and assuming $R_\mathrm{beam} \ll R_\mathrm{out}$, the beam-averaged column density can be written as

\begin{equation}
\langle N(\mathrm{H_2}) \rangle =
\frac{\dot{M}}
{\pi v_\mathrm{exp} \mu m_\mathrm{H} R_\mathrm{beam}},
\end{equation}

where $\dot{M}$ is the mass-loss rate, $v_\mathrm{exp}$ is the expansion velocity of the circumstellar envelope (CSE), $\mu$ is the mean molecular weight, and $m_\mathrm{H}$ is the mass of a hydrogen atom. We adopt a mean molecular weight of $\mu = 2.8$. The reference H$_2$ column densities can be used for the abundance calculations, depending on the radial extent of the molecular emission region within the CSE. Since the molecular emission is unresolved, we adopt a synthesized beam size of $\sim 5\arcsec$ and a distance of 180\,pc. The corresponding beam radius is

\begin{equation}
R_\mathrm{beam} = \frac{\theta}{2} D = 450~\mathrm{AU}
= 6.7 \times 10^{15}~\mathrm{cm}.
\end{equation}

Assuming a mass-loss rate of $\dot{M} = 6.0 \times 10^{-7}\,M_\odot\,\mathrm{yr^{-1}}$ and an expansion velocity of $v_\mathrm{exp} = 8.3~\mathrm{km\,s^{-1}}$, we derive a beam-averaged H$_2$ column density of

\begin{equation}
\langle N(\mathrm{H_2}) \rangle
\simeq 5.6 \times 10^{20}~\mathrm{cm^{-2}}.
\end{equation}

If the AlF emission is assumed to be confined to the inner circumstellar envelope within a radius of $22\, R_\ast$, similar to that inferred for $o$~Ceti \citep{saberi2022}, a higher H$_2$ column density is obtained. Adopting $R_\ast = 440\, R_\odot = 3.06 \times 10^{13}~\mathrm{cm}$ \citep{Lacour2009},  $\quad R = 22\, R_\ast = 6.73 \times 10^{14}~\mathrm{cm}$, and noting that for an $r^{-2}$ density distribution the column density scales inversely with radius, we obtain

\begin{equation}
\langle N(\mathrm{H_2}) \rangle_{22R_\ast}
= \langle N(\mathrm{H_2}) \rangle_\mathrm{beam}
\left(\frac{R_\mathrm{beam}}{22R_\ast}\right)
\simeq 5.6 \times 10^{21}~\mathrm{cm^{-2}}.
\end{equation}

Furthermore, to cross-check the beam-averaged column density, we estimate the H$_2$ column density using the CO column density measured in this study, $N(\mathrm{CO}) = 9.98 \times 10^{16}\,\mathrm{cm^{-2}}$. Assuming a fractional CO abundance relative to H$_2$ of $X(\mathrm{CO}) = 10^{-4}$, we derive an H$_2$ column density of $N(\mathrm{H_2}) = 9.98 \times 10^{20}\,\mathrm{cm^{-2}}$.

The H$_2$ column density derived from the CO abundance agrees within a factor of two with the beam-averaged estimate obtained from the adopted wind density distribution. In contrast, assuming a more compact region of $22\, R_\ast$ results in an H$_2$ column density approximately one order of magnitude higher, highlighting the sensitivity of the column density estimate to the adopted spatial extent.

\subsection{LTE analysis of AlF}
\label{sec:alf-lte}

\begin{figure}
    \centering
    \includegraphics[width=\linewidth]{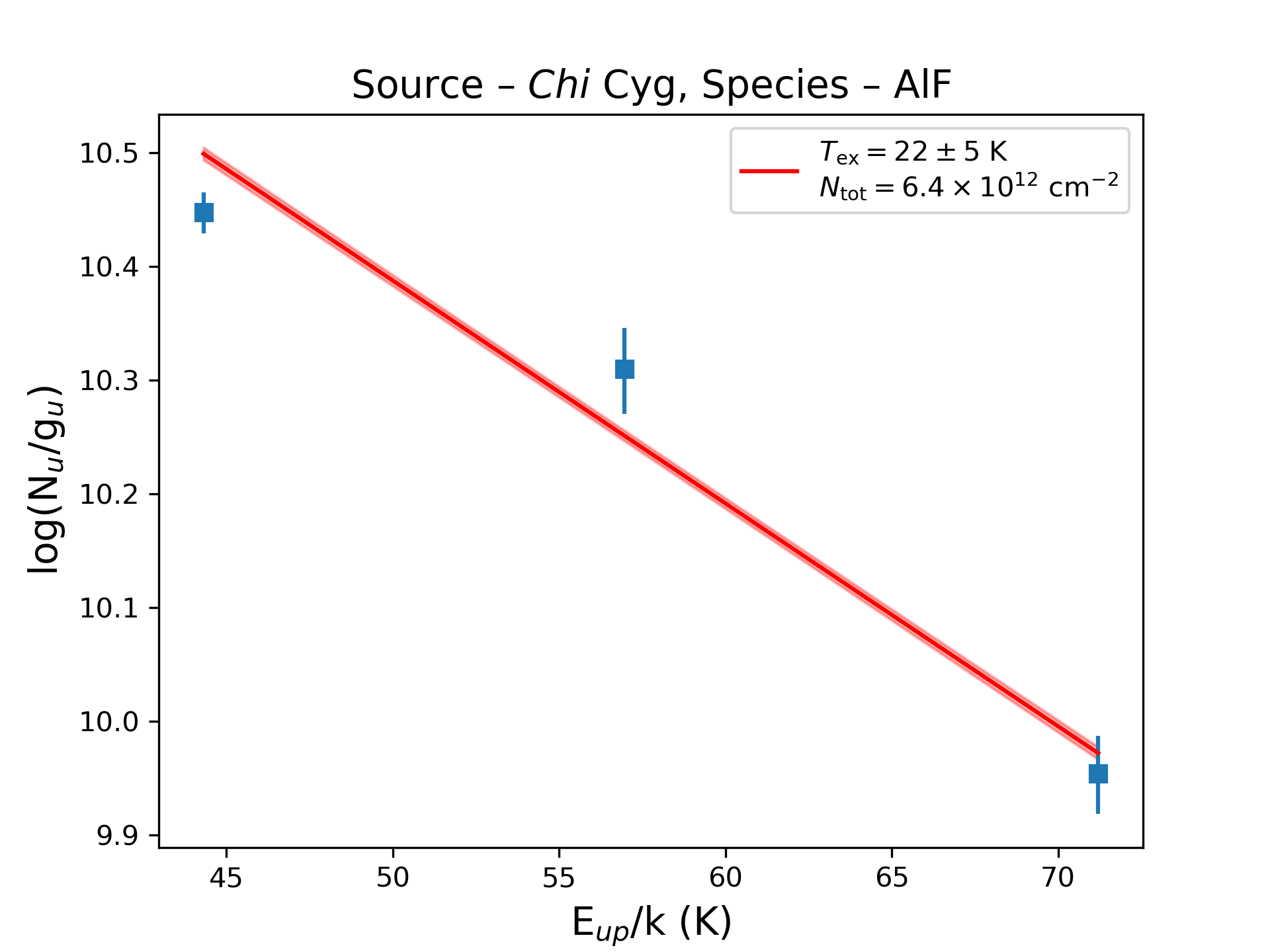}
    \caption{Rotational diagram of AlF for $\chi$ Cyg. Blue-filled squares represent the data points, and the vertical lines on each data point indicate the error bars. The solid red lines represent the fitted line.}   
    \label{fig:chicyg-RD}
\end{figure}

Owing to the availability of multiple lines, we perform a rotational diagram analysis, shown in Fig.~\ref{fig:chicyg-RD}. From this analysis, we derive an excitation temperature of ${T_{\rm ex}} = 22 \pm 5$~K and a column density of ${N_{\rm AlF}} = (6.4 \pm 2.55) \times 10^{12}$~cm$^{-2}$. 

Finally, to estimate the fractional abundances, we decided to use the beam-averaged $N(\mathrm{H_2})$ column density as the most conservative choice since the molecular emission is unresolved. This yields $X_{\mathrm{AlF}} \sim 1.14 \times 10^{-8}$, where the AlF column density was derived via a rotational diagram analysis (also see Table \ref{tab:col-den} for measured values using MCMC method). Figure~\ref{fig:alf} compares the observed spectra with LTE synthetic profiles obtained via both the RD and MCMC methods. The green profiles correspond to the column density derived from the RD analysis ($\sim 6.4 \times 10^{12}\ \mathrm{cm}^{-2}$). In contrast, the MCMC fitting required two separate parameter sets to match the observations: one yielding $\sim 2.5 \times 10^{12}\ \mathrm{cm}^{-2}$ for the $J = 7\text{--}6$ transition, and another yielding $\sim 5.0 \times 10^{12}\ \mathrm{cm}^{-2}$ for the $J = 8\text{--}7$ and $J = 9\text{--}8$ transitions.

However, the large uncertainty associated with the AlF column density, together with the uncertainty in the adopted H$_2$ column density, limits the accuracy of the derived fractional abundance. Furthermore, the rotational diagram analysis assumes that the populations of the rotational levels can be characterized by a single excitation temperature, which may not adequately represent the excitation conditions throughout the CSE.

\subsection{Non-LTE analysis of AlF}
\label{sec:alf-nlte}

\begin{figure}[h]
    \centering
    \includegraphics[width=\linewidth]{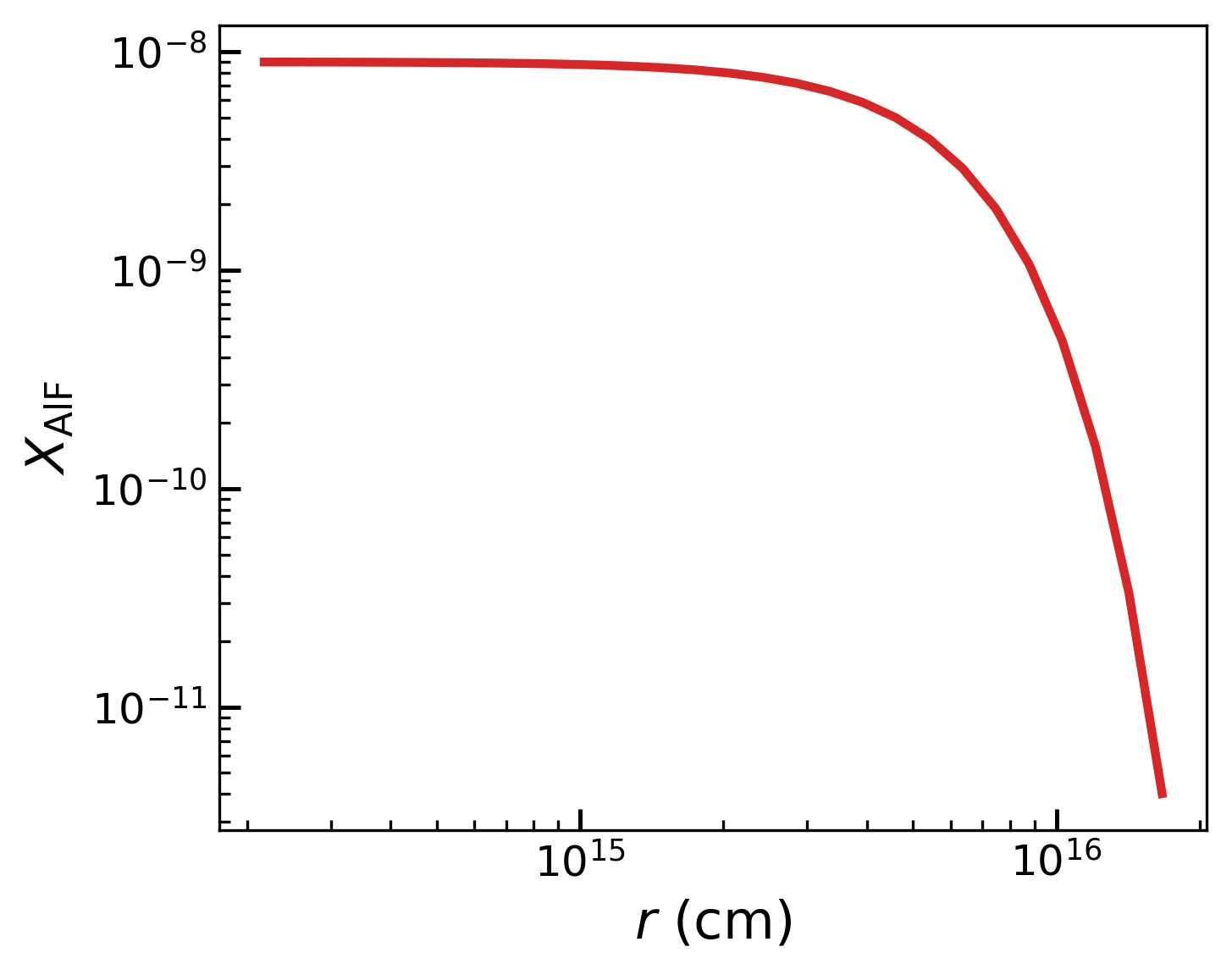}
    \caption{Abundance profiles of AlF of in CSE of $\chi$ $Cyg$.}
    \label{fig:alf-model-abun}
\end{figure}

Given the uncertainties associated with the LTE abundance estimate and possible departures from LTE excitation, we performed a non-LTE radiative transfer analysis using the RT code ALI. The methodology of the non-LTE calculations is described in Sect.~\ref{sec:rt_model}. Figure~\ref{fig:alf} shows the three observed transitions of AlF and the corresponding best-fit modeled profiles. Our best-fit model gives an initial fractional abundance of $f_0 = 9.0 \times 10^{-9}$ with an $e$-folding radius of $r_{\rm e} = 6.0 \times 10^{15}$~cm (see Fig.~\ref{fig:alf-model-abun}).

As can be seen in Fig.~\ref{fig:alf}, the non-LTE model overpredicts the emission of the $J=7-6$ transition and produces broader and flatter line profiles than observed, particularly for the $J=9-8$ transition. We also tested our best-fit models using an exponent of 0.7 \citep[e.g.,][]{DeBeck2010,Massalkhi2020} for the temperature profile. However, this modification resulted in only minimal changes to the model predictions and further worsened the agreement with the observed (J=7-6) transition. Additionally, we explored a step-function abundance distribution, adopting abundances of $f_0=1.0\times10^{-8}$ and $4.0\times10^{-9}$, with $R=4.0\times10^{15}$~cm. However, this approach also failed to reproduce all three observed transitions simultaneously. In particular, the (J=7-6) transition remains systematically overestimated by the best-fit global model. In contrast, the non-LTE model aims to reproduce all three transitions simultaneously using a single set of abundance parameters ($f_0$ and $r_{\rm e}$) and a common physical structure of the CSE. The global best-fit model therefore represents a compromise between the three transitions, 
whereas the LTE fitting approach allows greater flexibility in reproducing the observed line profiles. Consequently, the better agreement between the LTE synthetic spectra and the observations does not necessarily imply that the excitation of AlF is better described under LTE conditions.

Given the agreement between the measured flux of the $J=7-6$ transition and that previously reported from NOEMA observations, significant flux loss is unlikely to be the primary cause of the discrepancy between the observed and non-LTE modelled emission. The discrepancy may instead reflect limitations in the adopted radial abundance distribution and physical structure of the CSE, as well as uncertainties in the collisional rate coefficients. In particular, the extrapolation of the available AlF--H$_2$ collisional rate coefficients to temperatures above 70~K may introduce uncertainties in the calculated rotational level populations and, consequently, in the relative intensities of the modelled transitions.

The initial fractional abundance derived from the non-LTE analysis is approximately a factor of five higher than that estimated from the LTE analysis. However, these two abundance estimates are not directly comparable. While the LTE analysis provides a beam-averaged fractional abundance based on the ratio of the AlF and H$_2$ column densities, the non-LTE model yields the initial fractional abundance of AlF, which decreases with radial distance according to the adopted Gaussian abundance distribution. Furthermore, the non-LTE model accounts for radial variations in the kinetic temperature, gas density, and molecular excitation, whereas the rotational diagram analysis assumes a single excitation temperature. Differences in the treatment of molecular excitation and the spatial abundance distribution, together with uncertainties in the estimated H$_2$ column density, may therefore contribute to the difference between the two abundance estimates. Given the large uncertainty associated with the AlF column density derived from the rotational diagram analysis, the nominal factor-of-five difference should not be attributed solely to departures from LTE excitation.

\subsection{AlF non-detections toward other sources}

No AlF emission is detected toward T~Ari, UU~Aur, V460~Cyg, or WZ~Cas  within the sensitivity of our observations. T~Ari was observed with ALMA ACA, whereas the three carbon-rich sources UU~Aur, V460~Cyg, and WZ~Cas were observed with the IRAM~30m telescope. For each of the IRAM targets, the frequency setup covered three rotational transitions of AlF. None of these transitions were detected above the $3\sigma$ noise level. To quantify these non-detections, we derived upper limits on the AlF column density under the assumptions of LTE and optically thin emission, using synthetic spectra generated that are equivalent to the integrated intensity 3$\sigma$$\times$FWHM. For each source, we adopted a typical line width of $\Delta v \approx 6~\mathrm{km\,s^{-1}}$ and the measured rms noise. Following our expectation that AlF traces the inner wind, we assumed a compact emitting region, i.e., a source size smaller than the IRAM~30\,m beam. We explored two representative excitation temperatures, $T_{\mathrm{ex}} = 20$~K and $T_{\mathrm{ex}} = 100$~K.

We used all three AlF transitions (J = $3\rightarrow2$, $4\rightarrow3$, $5\rightarrow4$) simultaneously to estimate the upper limits. For a given $T_{\mathrm{ex}}$, we increased the AlF column density in the LTE model until the synthetic line amplitudes reached the $3\sigma$ detection threshold set by the rms noise (for 3$\rightarrow$2 transition 3 mk, 4$\rightarrow$3 transition 5 mK and for 5$\rightarrow$4 transition 7 mk) and the assumed line width. The corresponding column densities are then taken as $3\sigma$ upper limits. For UU~Aur, we obtain $N(\mathrm{AlF}) < 9 \times 10^{11}~\mathrm{cm^{-2}}$ for $T_{\mathrm{ex}} = 20~\mathrm{K}$ and $N(\mathrm{AlF}) < 1.5 \times 10^{12}~\mathrm{cm^{-2}}$ for $T_{\mathrm{ex}} = 100~\mathrm{K}$. For WZ~Cas, the corresponding limits are $N(\mathrm{AlF}) < 1.0 \times 10^{12}~\mathrm{cm^{-2}}$ for $T_{\mathrm{ex}} = 20~\mathrm{K}$ and $N(\mathrm{AlF}) < 3.0 \times 10^{12}~\mathrm{cm^{-2}}$ for $T_{\mathrm{ex}} = 100~\mathrm{K}$, and for V460~Cyg we find $N(\mathrm{AlF}) < 1.0 \times 10^{12}~\mathrm{cm^{-2}}$ for $T_{\mathrm{ex}} = 20~\mathrm{K}$ and $N(\mathrm{AlF}) < 2.5 \times 10^{12}~\mathrm{cm^{-2}}$ for $T_{\mathrm{ex}} = 100~\mathrm{K}$.

The increase of the upper limits with $T_{\mathrm{ex}}$ reflects the larger partition function and the redistribution of the AlF population over more rotational levels at higher temperature: for a fixed observational sensitivity, a higher total column density is required to populate the specific upper level strongly enough to produce a detectable line. These values therefore represent conservative $3\sigma$ upper limits on $N(\mathrm{AlF})$ for compact AlF emission in the inner envelopes of UU~Aur, WZ~Cas, and V460~Cyg, and they explicitly depend on the assumed excitation temperature and source size. The non-detections indicate that any AlF emission from these sources is below the sensitivity of the present observations. More sensitive and higher-angular-resolution observations are therefore required to place stronger constraints on the AlF abundance and spatial distribution in their circumstellar envelopes.

\subsection{Other molecular detections}

In addition to AlF, several other molecular species are detected within the observed frequency coverage. Toward $\chi$~Cyg, we identify emission from silicon-, sulfur-, carbon-, nitrogen- and phosphorus-bearing species, including SiO, $^{29}$SiO, $^{30}$SiO, Si$^{18}$O, SiS, SiC$_2$, SO, CS, $^{13}$CS, $^{13}$CN, CO, PN, and PO. Toward T~Ari, emission from SiO, SO, Si$^{18}$O, and $^{30}$SiO is detected. For the three carbon-rich sources observed with the IRAM~30m telescope, UU~Aur, V460~Cyg, and WZ~Cas, only $^{12}$CO~(1--0) and $^{13}$CO~(1--0) are clearly detected. We also detect $^{13}$CN transitions toward UU Aur.  All identified transitions are summarized in Table~\ref{tab:lines}, and the CO spectra of the IRAM targets are presented in Fig.~\ref{fig:iram-spectra}.

Because the primary focus of this study is to investigate AlF as a tracer of fluorine in AGB stars, the additional molecular detections are not discussed in the main text. Their excitation temperatures, column densities, molecular abundance ratios, isotopic ratios, and corresponding synthetic spectra are presented in Appendix~A. These ancillary results provide complementary information on the physical and chemical conditions of the circumstellar envelopes, particularly for $\chi$~Cyg.

\begin{figure}[hbtp!]
    \centering
    \includegraphics[width=\linewidth]{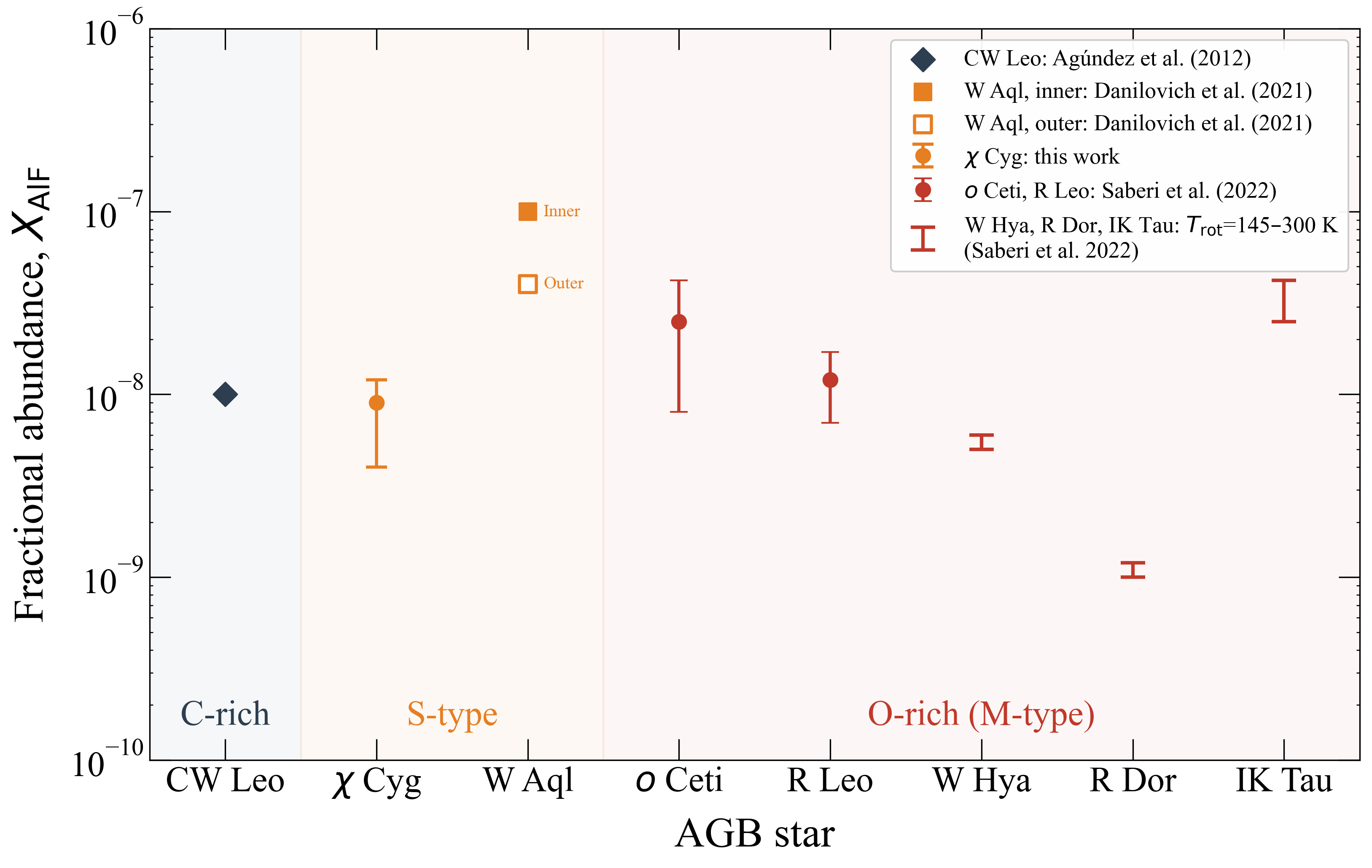}
    \caption{AlF abundances towards AGB stars of different chemical types. Abundances for the C-type star CW Leo \citep[or IRC+10216,][]{Agundez12} and the S-type stars $\chi$ Cyg (this work) and W Aql \citep{Danilovich21} were derived from best-fitting radiative transfer models, whereas those for the M-type stars were estimated using population diagram analysis \citep{saberi2022}.}
    \label{fig:abun-var}
\end{figure}

\section{Discussion \label{sec:4}}
We report the detection of AlF toward $\chi$~Cyg and derive its column density, excitation temperature, and fractional abundance. The derived AlF column density is beam-averaged; if the emission originates from a region substantially smaller than the ACA beam, the corresponding source-averaged column density would be higher. The estimated column density toward $\chi$~Cyg is of the order of $10^{12} \ \mathrm{cm^{-2}}$, which is 2–4 orders of magnitude lower than the values derived for the M-type oxygen-rich AGB stars $\it{o}$~Ceti, R~Dor, R~Leo, W~Hya, and IK~Tau, which lie in the range $10^{14}$–$10^{16}\ \mathrm{cm^{-2}}$ \citep{saberi2022}. 

The LTE fractional abundance of AlF toward $\chi$~Cyg is $1.89\times10^{-9}$, whereas the non-LTE radiative transfer
analysis yields an initial fractional abundance of $9.0\times10^{-9}$. These values fall within the range of AlF
abundances previously reported for M-type oxygen-rich AGB stars. However, direct comparison of these estimates is subject to uncertainties associated with the adopted excitation conditions, spatial abundance distributions, and angular resolutions of the observations.

The measured excitation temperature of AlF in $\chi$~Cyg ($\sim 22$~K) is substantially lower than that of the 
oxygen-rich sources, for which typical values of  $\sim$150--300~K are reported. 
This difference may arise, at least in part, from the different excitation energies of the AlF transitions sampled 
and the different angular resolutions of the observations. The higher angular resolution of the observations toward 
the oxygen-rich sources allows the warmer, more compact emission from the inner CSE to be better isolated. Furthermore, 
the excitation temperature derived from the rotational diagram represents an effective temperature under the LTE assumption and may not adequately reflect the excitation conditions throughout the AlF-emitting region. Although differences in the circumstellar chemistry of the stars may also play a role, the available observations do not allow us to distinguish between chemical and excitation effects.

We also targeted the following AlF (v = 0) pure-rotational transitions: $98.92024\ \mathrm{GHz}$ $\rightarrow$ AlF $J=3\rightarrow2$,  $131.89159\ \mathrm{GHz}$ $\rightarrow$ AlF $J=4\rightarrow3$, and  $164.86770\ \mathrm{GHz}$ $\rightarrow$ AlF $J=5\rightarrow4$, towards the three C-type AGB stars WZ Cas, UU Aur, and V460 Cyg. These sources are predicted to be efficient fluorine producers in stellar-yield models \citep{Abia15}. Each target was observed for approximately 17 hours (total integration time). However, no AlF emission was detected in any of the observed sources; we therefore report non-detections toward WZ Cas, UU Aur, and V460 Cyg (and also include T~Ari in the list of non-detections, based on ALMA ACA data). The non-detection in T~Ari, observed with ALMA-ACA, suggests that higher-resolution and higher-sensitivity observations are required to detect possible compact AlF emission. For WZ~Cas, UU~Aur, and V460~Cyg, all observed with the IRAM~30m telescope, the absence of detectable AlF emission is likely related to the limited frequency coverage, which primarily targeted low-excitation transitions. Perhaps AlF is mainly produced in the warm inner regions of the CSE, where the gas temperature is high enough to populate higher-excitation transitions. Furthermore, the intrinsic line strengths of the lower-$J$ transitions are weaker than those of the higher-$J$ transitions, which may further contribute to the non-detections. Hence, high-sensitivity future observations of higher-$J$ transitions are required to confirm whether AlF is present in these sources.

In addition to AlF, the spectral coverage provides complementary information on the molecular composition of the observed circumstellar envelopes. Toward $\chi$~Cyg, several silicon-, sulfur-, carbon-, and phosphorus-bearing species are detected, with derived excitation temperatures spanning approximately 19--71~K and column densities of $\sim10^{12}$--$10^{17}$~cm$^{-2}$ (Appendix~A). The molecular ratios PN/PO $=0.19\pm0.06$ and SiS/SiO $=0.0449\pm0.0032$ provide additional constraints on the circumstellar chemistry of this S-type AGB star. We also derive isotopologue column-density ratios including $^{12}$CS/$^{13}$CS $=45.0\pm5.9$, $^{28}$SiO/$^{29}$SiO $=4.51\pm0.33$, $^{28}$SiO/$^{30}$SiO $=4.15\pm1.06$, and Si$^{16}$O/Si$^{18}$O $=43.2\pm5.0$. These values are discussed in detail in Appendix~A. Because several of these estimates rely on a limited number of transitions and may be affected by differences in excitation, optical depth, and emitting-region size, they should be interpreted with caution. For the three carbon-rich IRAM targets, the detected $^{12}$CO~(1--0)/$^{13}$CO~(1--0) intensity ratios also provide additional information on their circumstellar isotopic properties.

Finally, in Fig. ~\ref{fig:abun-var}, we show comparisons of AlF fractional abundances, relative to H$_2$, inferred towards a sample of AGB stars with different chemical types. For the carbon-rich star CW~Leo, radiative-transfer modeling yields an abundance of approximately
$1.0\times10^{-8}$ \citep{Agundez12}. For the S-type star $\chi$~Cyg, our radiative transfer models
reproduce the three observed AlF transitions with the global line fits favouring
$f_0 \approx 9.0 \times 10^{-9}$.

For another S-type star, W~Aql, \citet{Danilovich21} derived a higher AlF abundance, decreasing from $1.0\times10^{-7}$
in the inner envelope to $4.0\times10^{-8}$ in the outer region of their adopted abundance distribution.

The oxygen-rich sources show a substantial spread in their inferred AlF abundances. Using population-diagram analysis
and estimates of the H$_2$ column density, \citet{saberi2022} obtained abundances of
$(2.5\pm1.7)\times10^{-8}$ towards $o$~Ceti and $(1.2\pm0.5)\times10^{-8}$ towards R~Leo.
For assumed rotational temperatures of 145 and 300~K, the corresponding abundance estimates span
$(1.0$--$1.2)\times10^{-9}$ for R~Dor, $(5.0$--$6.0)\times10^{-9}$ for W~Hya, and
$(2.5$--$4.2)\times10^{-8}$ for IK~Tau. Thus, R~Dor and W~Hya have lower inferred abundances than CW~Leo and the higher-abundance model for $\chi$~Cyg, whereas $o$~Ceti, R~Leo, and IK~Tau have comparable or higher values.

This comparison reveals no clear monotonic dependence of the AlF abundance on stellar chemical type within the selected sample. However, the abundance estimates are not directly comparable. The radiative transfer results rely on adopted radial abundance profiles, whereas the population diagram estimates depend on assumed excitation conditions, emitting regions, and H$_2$ column densities. Moreover, we obtained the observations with different facilities, instrumental configurations, and angular resolutions. These methodological and observational differences, along with the uncertainties in the individual abundance estimates, must therefore be considered when interpreting the apparent source-to-source variations.

\section{Conclusions \label{sec:5}}
We searched for AlF emission toward a sample of five AGB stars comprising one S-type star ($\chi$~Cyg), one M-type star (T~Ari), and three C-type stars (UU~Aur, V460~Cyg, and WZ~Cas). The first two sources were observed with ALMA ACA, while the three carbon-rich sources were observed with the IRAM~30,m telescope. The main conclusions of this study are summarized as follows.

\begin{itemize}

\item We detect three rotational transitions of AlF toward the S-type AGB star $\chi$~Cyg, making it the only AlF detection in our sample. No AlF emission is detected toward T~Ari, UU~Aur, V460~Cyg, or WZ~Cas above the $3\sigma$ sensitivity limits of the observations.

\item From a rotational-diagram analysis of the three detected AlF transitions toward $\chi$~Cyg, we derive an excitation temperature  of $T_{\rm ex}=22\pm5$~K and a column density of  $N_{\rm AlF}=(6.4\pm2.55)\times10^{12}$~cm$^{-2}$, corresponding to a beam-averaged fractional abundance of 
$X_{\rm AlF/H_2}\sim1.14\times10^{-8}$. The best-fit non-LTE model, obtained by simultaneously fitting all three transitions,  yields an initial fractional abundance of $f_0=9.0\times10^{-9}$ and an $e$-folding radius of $r_{\rm e}=6.0\times10^{15}$~cm and this is the preferred value. Although the abundance derived from the non-LTE analysis 
is slightly lower than the LTE abundance, these two estimates are not directly comparable because of their 
different definitions and underlying assumptions. The relatively low excitation temperature compared with previous 
AlF measurements toward oxygen-rich AGB stars may partly reflect the lower-excitation transitions sampled by the present observations and possible departures from LTE excitation. Because the AlF emission remains unresolved at the $\sim5\arcsec$ angular resolution of the ACA data, the derived column density and fractional abundance may also be affected by beam dilution and should therefore be interpreted with caution.

\item From the non-detection of ALF in our IRAM observations, we derive $3\sigma$ upper limits to the AlF column density of $N(\mathrm{AlF}) < (0.9\text{--}1.5)\times10^{12}\,\mathrm{cm}^{-2}$ for UU~Aur, $N(\mathrm{ALF}) < (1\text{--}3)\times10^{12}\,\mathrm{cm}^{-2}$ for WZ~Cas, and $N(\mathrm{AlF}) < (1\text{--}2.5)\times10^{12}\,\mathrm{cm}^{-2}$ for V460 Cyg source, assuming excitation temperatures of $20$ and $100\,\mathrm{K}$. Also estimate an upper limit of AlF column density towards T Ari $\rm{<1.72\times10^{12}\ cm^{-2}}$ assuming an excitation temperature of about 100 K. 

\item The observed frequency coverage also reveals several additional molecular species. Toward $\chi$~Cyg, we detect silicon-, sulfur-, carbon-, and phosphorus-bearing molecules and their isotopologues, with LTE excitation temperatures of approximately $19$--$71$~K and column densities spanning $\sim10^{12}$--$10^{17}$~cm$^{-2}$. Toward T~Ari, SiO, SO, Si$^{18}$O, and $^{30}$SiO are detected, whereas the IRAM~30,m spectra of UU~Aur, V460~Cyg, and WZ~Cas show clear $^{12}$CO~(1--0) and $^{13}$CO~(1--0) emission. A detailed analysis of these ancillary molecular detections is presented in Appendix~A.

\item For $\chi$~Cyg, we additionally derive several molecular and isotopologue column-density ratios, including $^{12}$CS/$^{13}$CS, $^{28}$SiO/$^{29}$SiO, $^{28}$SiO/$^{30}$SiO, $^{29}$SiO/$^{30}$SiO, and Si$^{16}$O/Si$^{18}$O, as well as the PN/PO and SiS/SiO abundance ratios. These measurements provide complementary information on the circumstellar chemistry and isotopic composition of $\chi$~Cyg. However, because some of these ratios are based on a limited number of transitions and may be affected by optical-depth effects, excitation differences, and different emitting-region sizes, they should be regarded as indicative rather than precise measurements of the corresponding elemental isotopic ratios.

\item The non-detection of AlF toward four of the five sources does not necessarily imply a low fluorine abundance. In the three carbon-rich targets, the IRAM~30,m observations probe only relatively low-$J$ AlF transitions and have a large beam compared with the expected size of the inner circumstellar envelope. If AlF is predominantly concentrated in a compact, warm region close to the star, its emission may therefore be strongly beam diluted and remain below the sensitivity of the present observations. The ACA observations are likewise insufficient to resolve such compact emission. Future observations with higher angular resolution and sensitivity, together with coverage of higher-$J$ AlF transitions spanning a wider range of excitation energies, are needed to better constrain the abundance, excitation, and spatial distribution of AlF in these AGB stars.

\end{itemize}

\begin{acknowledgements}
This paper makes use of the following ALMA data: ADS/JAO.ALMA\#2021.2.00147.S. ALMA is a partnership of ESO (representing its member states), NSF (USA) and NINS (Japan), together with NRC (Canada), MOST and ASIAA (Taiwan), and KASI (Republic of Korea), in cooperation with the Republic of Chile. This work is based on observations carried out under project number 065-24 with the IRAM 30-meter telescope. IRAM is supported by INSU/CNRS (France), MPG (Germany) and IGN (Spain). The Joint ALMA Observatory is operated by ESO, AUI/NRAO, and NAOJ. The project is funded by the Research Council of Norway, ESGC project (project No. 335497).
\end{acknowledgements}

\bibliographystyle{aa}
\bibliography{references}{}

\appendix

\section{Additional molecular and isotopologue results}
\label{app:additional}

The frequency coverage of the ALMA ACA observations toward $\chi$~Cyg contains several molecular species in addition to AlF. In this Appendix, we summarize these ancillary detections and their derived excitation properties, and discuss selected molecular and isotopologue ratios. These results provide complementary information on the physical and chemical conditions in its CSE, but are not central to the AlF analysis presented in the main text.

\subsection{Molecular detections toward $\chi$~Cyg}
\label{app:molecules}

The additional detected species span carbon-, silicon-, sulfur-, nitrogen- and phosphorus-bearing molecules. Their identified transitions are listed in Table~\ref{tab:lines}, while the column densities, excitation temperatures, and fractional abundances derived under the LTE assumption are summarized in Table~\ref{tab:col-den}. The corresponding observed and synthetic spectra are shown in Figs.~\ref{fig:sio} and \ref{fig:all-others}.

\subsubsection{Carbon-bearing species}

We detect the most abundant CO species with a clear emission peak (see Fig. \ref{fig:all-others}). In addition to CO, we detect $^{13}$CN and $^{13}$CS toward $\chi$~Cyg. CO has the highest derived column density in the molecular inventory, $N({\rm CO})=(9.98\pm0.96)\times10^{16}$~cm$^{-2}$, with an excitation temperature of $21.49\pm1.74$~K.  Our estimated CO abundance of $(1.78 \pm 0.17)\times10^{-4}$ is consistent with the values derived from models that best reproduce the observations presented by \citet{Ramstedt2009} and \citet{Schoier2011}. The carbon isotopologue information provided by CS and $^{13}$CS is discussed further in Sect.~\ref{app:carbon-ratio}.

\subsubsection{Silicon-bearing species}

\begin{figure*}
\centering
\includegraphics[width=\textwidth]{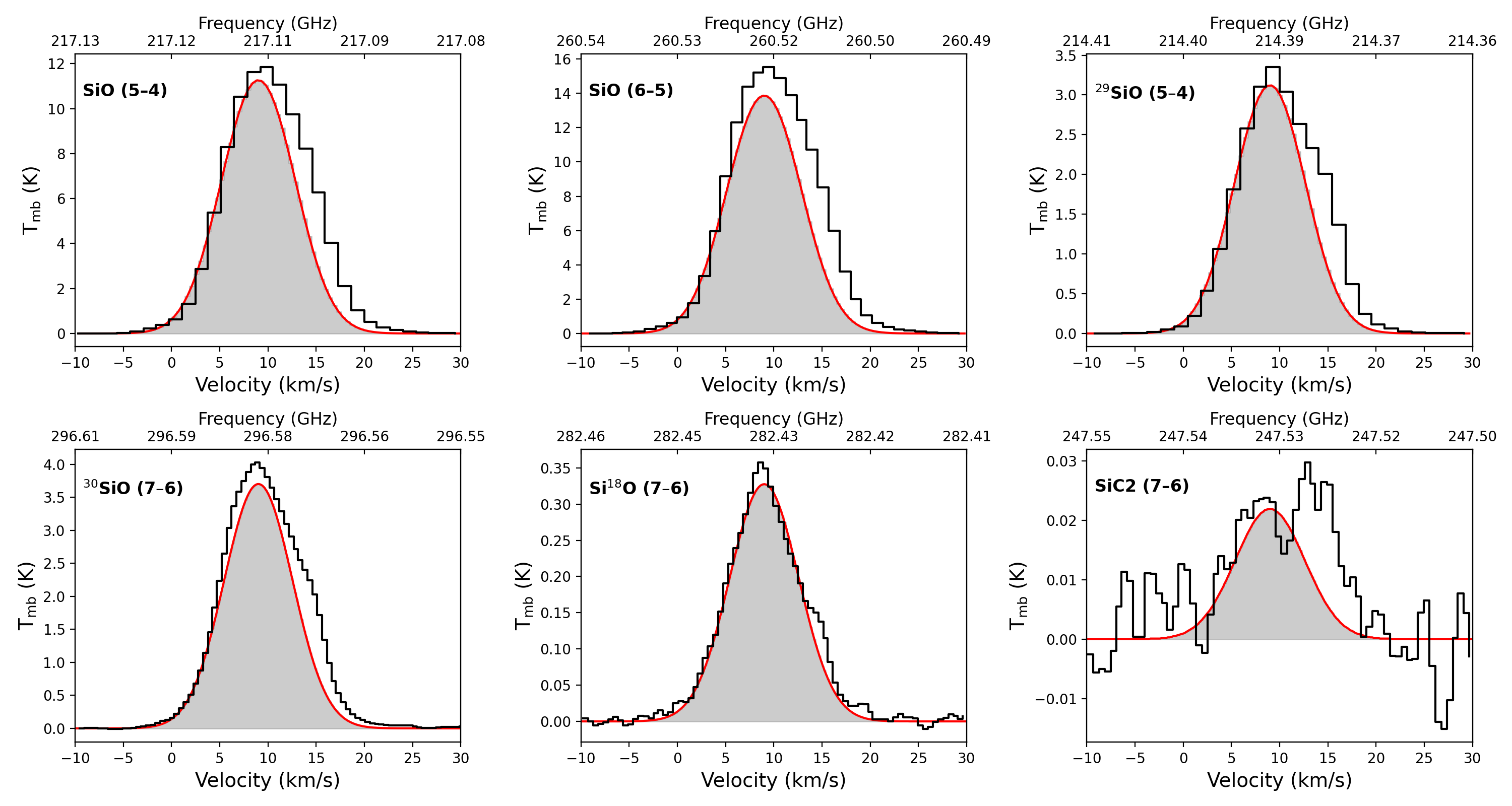}
\caption{Observed and synthetic spectra of the silicon-bearing species detected toward $\chi$~Cyg. The black curves show the observed spectra and the red curves show the corresponding LTE synthetic spectra.}
\label{fig:sio}
\end{figure*}

We detect two transitions of SiO together with the one transition of each isotopologue $^{29}$SiO, $^{30}$SiO, and Si$^{18}$O, as well as one transition of SiC$_2$ (see Table \ref{tab:lines}). The observed and synthetic spectra of these species are shown in Fig.~\ref{fig:sio}. The derived column densities span approximately $4\times10^{12}$--$2\times10^{14}$~cm$^{-2}$. The corresponding excitation temperatures range from $\sim29$ to $71$~K. SiO, $^{30}$SiO, and SiC$_2$ have relatively high fitted excitation temperatures of $\sim64$--$71$~K, whereas $^{29}$SiO and Si$^{18}$O yield lower values of $\sim29$--$32$~K. Furthermore, we compared our derived fractional abundances of SiO, $^{29}$SiO, and $^{30}$SiO, $(3.45\pm0.24)\times10^{-7}$, $(7.64\pm0.49)\times10^{-8}$, and $(8.30\pm2.11)\times10^{-8}$, respectively, with those reported by Sch{\"o}ier et al. (2011). Our values are lower by factors of approximately 38, 24, and 8, respectively, than the corresponding abundances listed in their Table~3. The SiO abundance derived towards $\chi$ Cyg by \cite{Ramstedt2009} is comparable to that reported by \cite{Schoier2011}. At the adopted distance of 180~pc, our angular resolution of approximately $5''$ corresponds to a projected physical scale of 900~au. The comparison must therefore account for the spatial averaging of our measurements and the radially varying abundance profiles adopted in their radiative-transfer modelling. Differences in spatial sampling and modelling assumptions may contribute to the discrepancy, but the physical resolution alone does not establish agreement between the abundance estimates. The SiO line ratio and SiO isotopologue ratios are discussed separately in Sects.~\ref{app:sio-ratio} and \ref{app:si-isotopes}.

\subsubsection{Sulfur-bearing species}

Several sulfur-bearing molecules are detected toward $\chi$~Cyg, including SO, CS, $^{13}$CS, and SiS. Their derived column densities range from $\sim10^{12}$ to $6\times10^{13}$~cm$^{-2}$, while the fitted excitation temperatures span approximately $26$--$65$~K. Among these species, SiS has the highest fitted excitation temperature, $65.18\pm9.79$~K. The sulfur chemistry is discussed further in Sect.~\ref{app:sulfur}.

\subsubsection{Phosphorus-bearing species}

\begin{figure*}
\centering
\includegraphics[width=\textwidth]{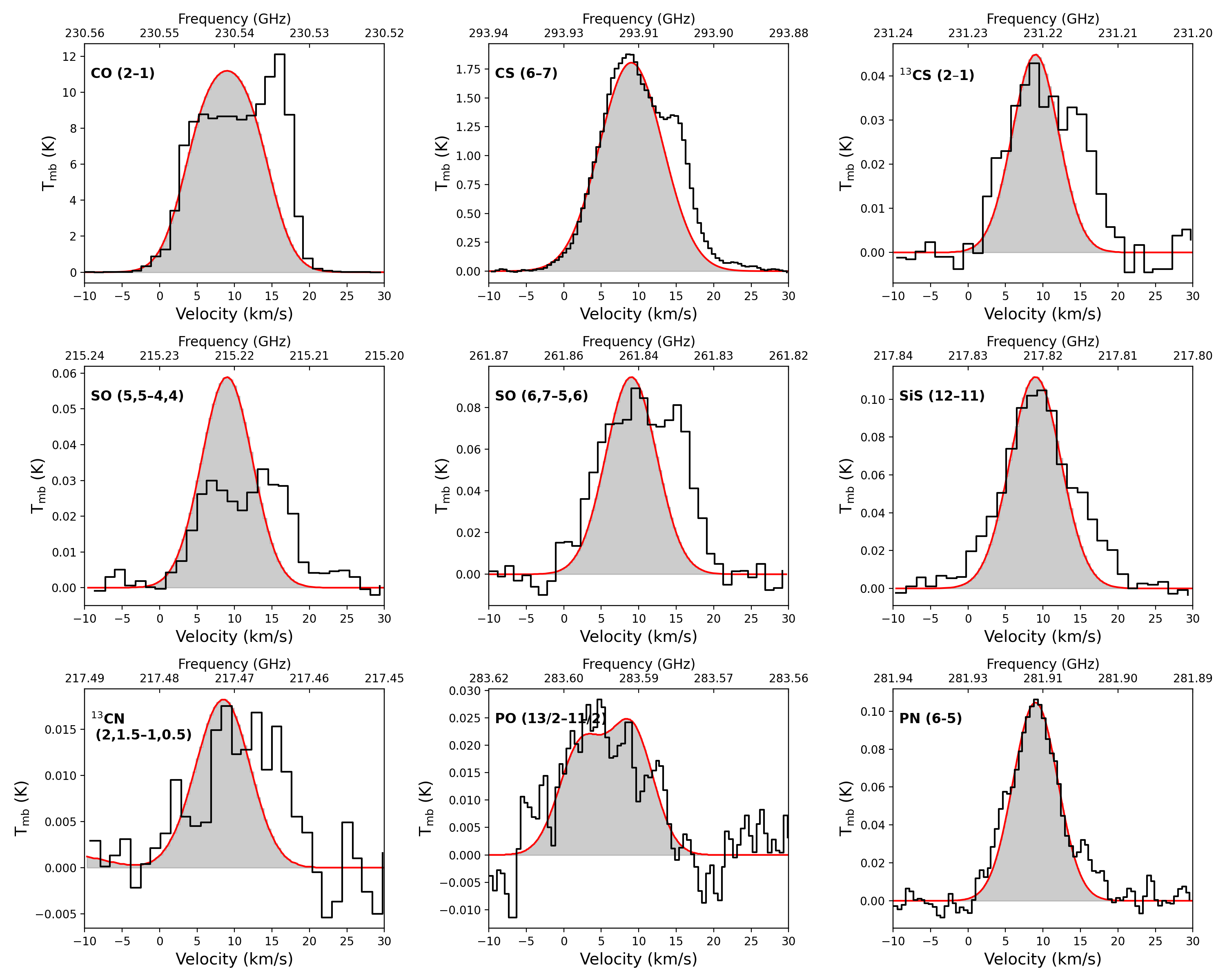}
\caption{Observed and synthetic spectra of the additional molecular species detected toward $\chi$~Cyg. The black curves show the observed spectra and the red curves show the corresponding LTE synthetic spectra.}
\label{fig:all-others}
\end{figure*}

We identify PO and PN transitions toward $\chi$~Cyg. We derive column densities of $(6.41\pm1.88)\times10^{12}$~cm$^{-2}$ for PO and $(1.20\pm0.15)\times10^{12}$~cm$^{-2}$ for PN, with excitation temperatures of $50.98\pm10.07$ and $37.71\pm6.06$~K, respectively. Their observed and synthetic spectra are presented in Fig.~\ref{fig:all-others}. The PN/PO ratio is discussed in Sect.~\ref{app:phosphorus}.

\begin{table*}[t]
\centering
\caption{Column densities, excitation temperatures, and fractional abundances 
of the detected species toward $\chi$~Cyg. AlF is included for completeness; 
its analysis is discussed in Sect.~\ref{sec:3}.}
\label{tab:col-den}

\begin{tabular}{lccc}
\hline\hline
Species 
& Column density 
& Excitation temperature 
& Fractional abundance \\
& (cm$^{-2}$) 
& (K) 
& ($N/N_{\mathrm{H_2}}$) \\
\hline
AlF        
& $(2.5-5.0)\times10^{12}$ & 20-70 & $(4.46-8.92)\times10^{-9}$ \\

CO         
& $(9.98 \pm 0.96)\times10^{16}$ 
& $21.49 \pm 1.74$ 
& $(1.78 \pm 0.17)\times10^{-4}$ \\

SO         
& $(8.97 \pm 0.89)\times10^{12}$ 
& $31.16 \pm 2.05$ 
& $(1.60 \pm 0.16)\times10^{-8}$ \\

CS         
& $(5.81 \pm 0.77)\times10^{13}$ 
& $41.69 \pm 8.80$ 
& $(1.04 \pm 0.14)\times10^{-7}$ \\

$^{13}$CS  
& $(1.29 \pm 0.16)\times10^{12}$ 
& $26.12 \pm 3.78$ 
& $(2.30 \pm 0.28)\times10^{-9}$ \\

$^{13}$CN  
& $(4.97 \pm 2.84)\times10^{12}$ 
& $51.37 \pm 17.21$ 
& $(8.88 \pm 5.07)\times10^{-9}$ \\

PO         
& $(6.41 \pm 1.88)\times10^{12}$ 
& $50.98 \pm 10.07$ 
& $(1.14 \pm 0.34)\times10^{-8}$ \\

PN         
& $(1.20 \pm 0.15)\times10^{12}$ 
& $37.71 \pm 6.06$ 
& $(2.14 \pm 0.27)\times10^{-9}$ \\

SiO        
& $(1.93 \pm 0.13)\times10^{14}$ 
& $67.84 \pm 9.62$ 
& $(3.45 \pm 0.24)\times10^{-7}$ \\

SiS        
& $(8.67 \pm 0.26)\times10^{12}$ 
& $65.18 \pm 9.79$ 
& $(1.55 \pm 0.05)\times10^{-8}$ \\

Si$^{18}$O 
& $(4.47 \pm 0.47)\times10^{12}$ 
& $31.58 \pm 3.32$ 
& $(7.98 \pm 0.84)\times10^{-9}$ \\

$^{29}$SiO 
& $(4.28 \pm 0.28)\times10^{13}$ 
& $28.89 \pm 7.56$ 
& $(7.64 \pm 0.49)\times10^{-8}$ \\

$^{30}$SiO 
& $(4.65 \pm 1.18)\times10^{13}$ 
& $71.03 \pm 22.11$ 
& $(8.30 \pm 2.11)\times10^{-8}$ \\

SiC$_2$    
& $(3.81 \pm 0.30)\times10^{12}$ 
& $64.08 \pm 8.67$ 
& $(6.80 \pm 0.54)\times10^{-9}$ \\
\hline
\end{tabular}

\tablefoot{
Fractional abundances are calculated using the beam-averaged H$_2$ column 
density $N_{\mathrm{H_2}}\simeq5.6\times10^{20}$~cm$^{-2}$ derived in 
Sect.~\ref{sec:3.1}.
}

\end{table*}

\subsection{Molecular and isotopologue ratios}
\label{app:ratios}

Selected molecular and isotopologue column-density ratios derived toward $\chi$~Cyg are listed in Table~\ref{tab:derived_ratios}. These ratios can provide useful information on circumstellar chemistry and isotopic composition. However, direct conversion of molecular isotopologue ratios into elemental isotope ratios requires caution because the transitions may differ in optical depth, excitation conditions, and spatial distribution. The ratios presented below should therefore be regarded primarily as observational constraints.

\begin{table}[t]
\centering
\caption{Selected molecular and isotopologue column-density ratios toward
$\chi$~Cyg. The quoted uncertainties correspond to $1\sigma$ errors
propagated from the fitted column densities.}
\label{tab:derived_ratios}

\begin{tabular}{lc}
\hline
Ratio & Value \\
\hline
CS/$^{13}$CS           & $45.0 \pm 5.9$      \\
SiO/$^{29}$SiO         & $4.51 \pm 0.33$    \\
SiO/$^{30}$SiO         & $4.15 \pm 1.06$    \\
$^{29}$SiO/$^{30}$SiO & $0.92 \pm 0.24$     \\
SiO/Si$^{18}$O         & $43.2 \pm 5.0$      \\
PN/PO                  & $0.187 \pm 0.058$ \\
SiS/SiO                & $0.0449 \pm 0.0032$ \\
\hline
\end{tabular}
\end{table}

\subsubsection{Carbon isotopologue ratios}
\label{app:carbon-ratio}

From the fitted CS and $^{13}$CS column densities toward $\chi$~Cyg, we derive
\begin{equation}
\frac{N({\rm CS})}{N(^{13}{\rm CS})}=45.0\pm5.9.
\end{equation}
If both isotopologues trace the same gas and are sufficiently optically thin, this ratio can provide an approximate constraint on the circumstellar $^{12}$C/$^{13}$C ratio. Our estimated 12C/13C ratio is consistent with the value measured from $\rm{^{12}CO/^{13}CO}$ ratio $\sim$ 43$\pm$6, and is slightly lower than the value obtained using HCN and H$^{12}$CN/H$^{13}$CN ratio of 56$\pm$28. 

Previous measurements of carbon isotope ratios in AGB stars span a broad range. For S-type stars, \citet{Wallerstein2011} derived an average $^{12}$C/$^{13}$C ratio of $35\pm6$, while \citet{Ramstedt2014} found a median $^{12}$CO/$^{13}$CO abundance ratio of 26 for their S-type sample. Our estimated $^{12}$C/$^{13}$C ratio is consistent with the value of $43\pm6$ inferred from the $^{12}$CO/$^{13}$CO abundance ratio and is slightly lower than the central value of $56\pm28$ inferred from the H$^{12}$CN/H$^{13}$CN abundance ratio.  Previous single-dish CO observations toward $\chi$~Cyg yielded values of approximately 33--40. In contrast, high-angular-resolution observations by \citet{Hoai2024} revealed substantially lower local $^{12}$CO/$^{13}$CO and H$^{12}$CN/H$^{13}$CN emission ratios in parts of the envelope, illustrating that measured isotopologue ratios can vary with position, velocity, and optical depth.

Our CS/$^{13}$CS column-density ratio is therefore broadly compatible with previous circumstellar estimates for $\chi$~Cyg and other S-type AGB stars. Nevertheless, because CS and $^{13}$CS have different fitted excitation temperatures and the optical depth of the main isotopologue is uncertain, we do not interpret the value as a precise elemental $^{12}$C/$^{13}$C ratio.

For the three carbon-rich sources observed with the IRAM~30,m telescope, the measured $^{12}$CO~(1--0)/$^{13}$CO~(1--0) integrated-intensity ratios are 3.56, 39.90, and 35.42 for WZ~Cas, UU~Aur, and V460~Cyg, respectively. These are line-intensity ratios rather than elemental isotope ratios and may be strongly affected by the optical depth of $^{12}$CO.

\begin{figure}
\centering
\includegraphics[width=0.75\textwidth]{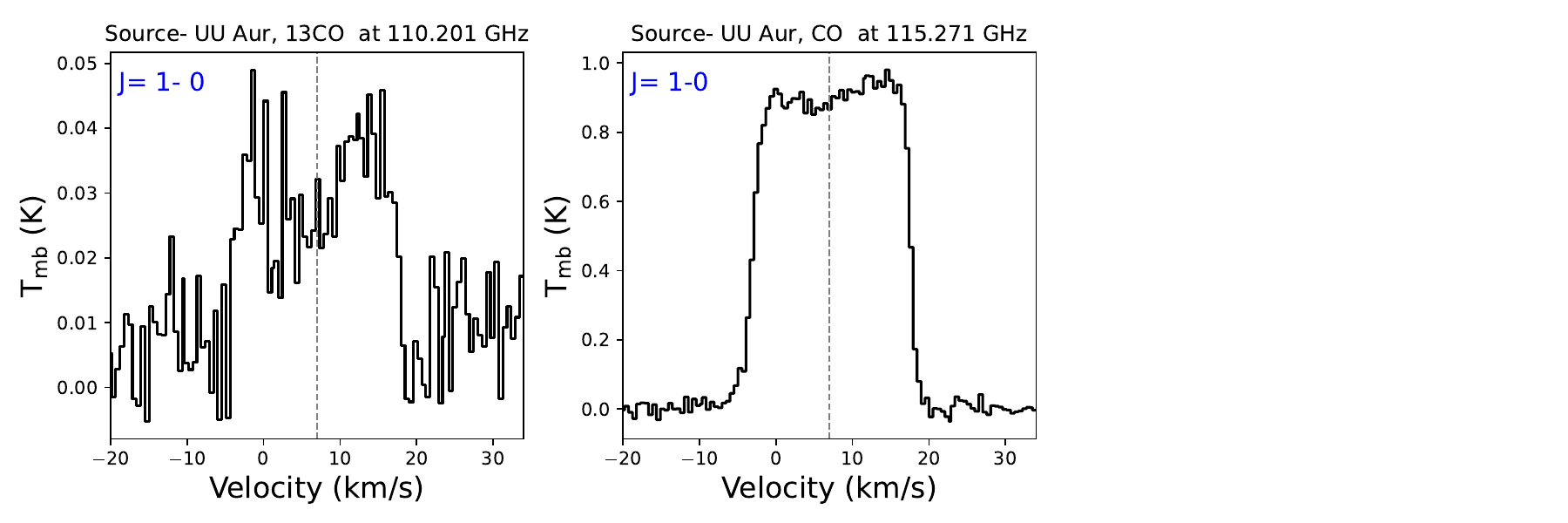}
\includegraphics[width=0.75\textwidth]{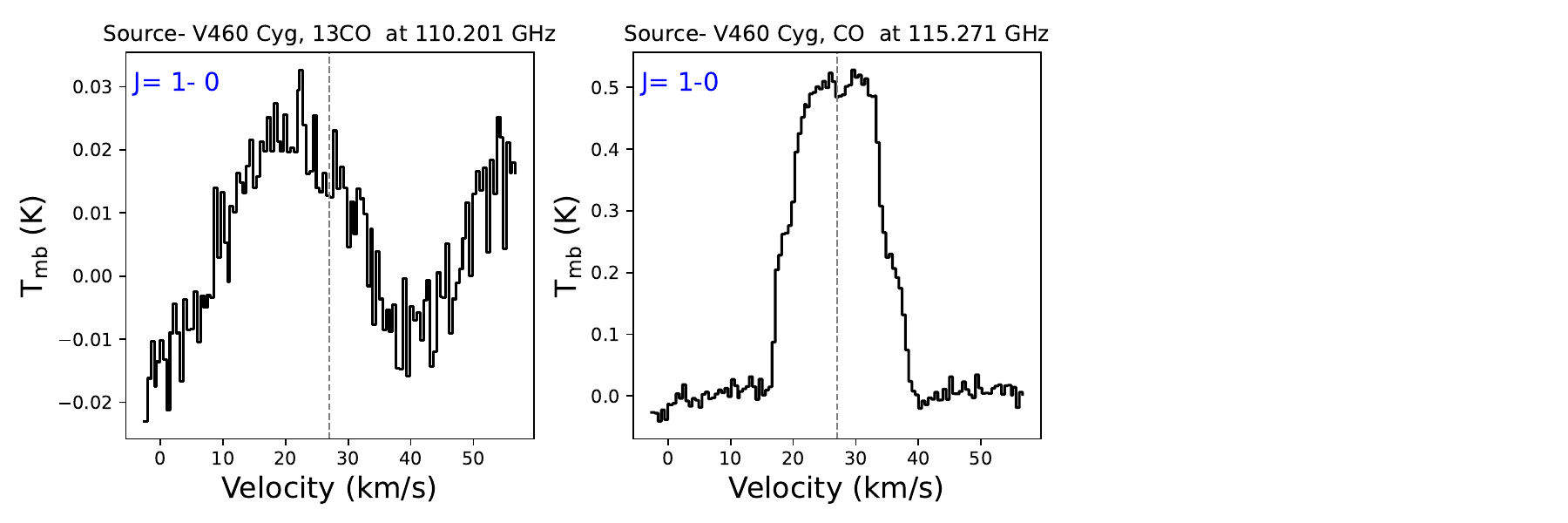}
\includegraphics[width=0.75\textwidth]{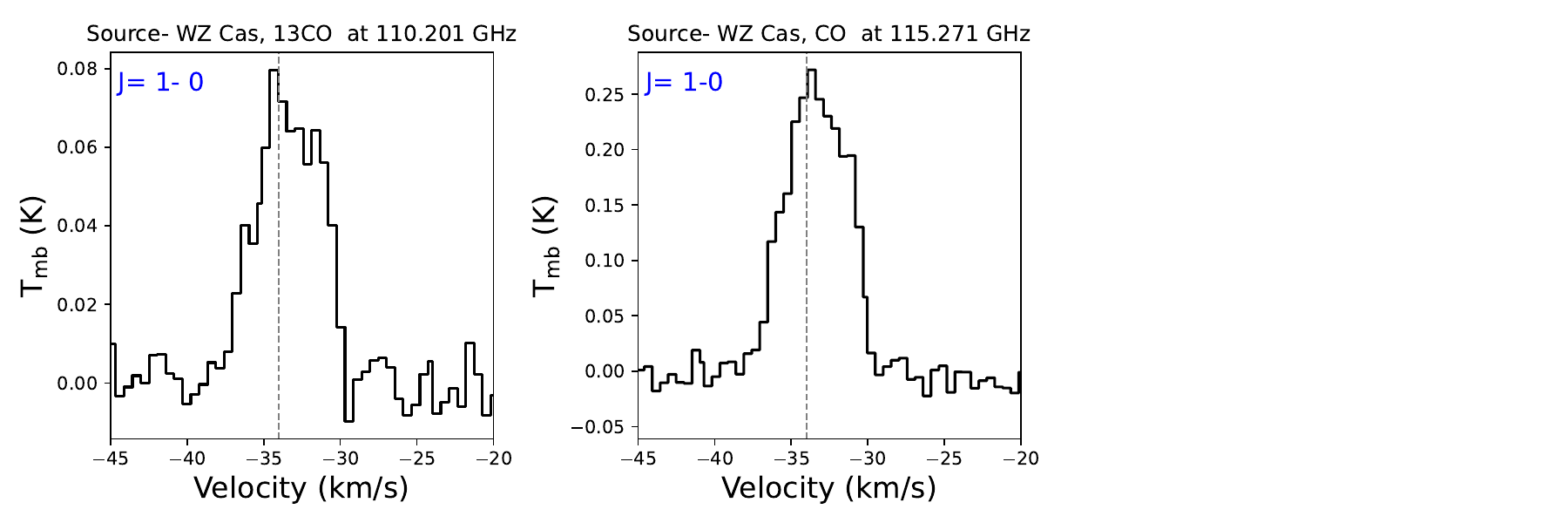}
\caption{IRAM~30,m spectra of the CO isotopologues toward UU~Aur, V460~Cyg, and WZ~Cas. The black curves show the observed spectra, and the dash-dotted vertical lines indicate the adopted $V_{\rm LSR}$ of each source.}
\label{fig:iram-spectra}
\end{figure}

\subsubsection{SiO line ratio}
\label{app:sio-ratio}

We measure an integrated-intensity ratio of
\begin{equation}
\frac{I[\mathrm{SiO}(5-4)]}{I[\mathrm{SiO}(6-5)]}=0.76,
\end{equation}
toward $\chi$~Cyg, while a ratio of 0.91 is obtained when the spectra are extracted within a 10$^{\prime\prime}$ aperture. \citet{Hoai2024} reported a ratio of 0.81 from high-resolution NOEMA observations and a ratio of approximately 0.7 from the same ALMA ACA dataset used here, although using a different extraction aperture. Their LTE morpho-kinematic model predicts ratios of approximately 0.5--0.6, lower than the observed values. Similar discrepancies between observed and modelled SiO line ratios have also been reported for other nearby AGB stars \citep{Debeck2018,Winters2022}.

For $\chi$~Cyg, however, the LTE synthetic spectra from our analysis yield a $\mathrm{SiO}(5-4)/(6-5)$ ratio of $\sim$0.83, which is consistent with the observed ratio of 0.76 within the uncertainties. The corresponding best-fit line opacities are $\tau_{5-4}\simeq0.24$ and $\tau_{6-5}\simeq0.29$, with a best-fit excitation temperature of approximately 67~K. The moderate optical depths indicate that both transitions are close to the optically thin regime. Given the limited number of observed transitions, however, this agreement should not be interpreted as a unique constraint on the physical conditions or structure of the emitting region. The difference between the predicted ratios may therefore reflect differences in the adopted physical and morphological structure rather than necessarily requiring non-LTE excitation.

\subsubsection{Silicon isotopologue column-density ratios}
\label{app:si-isotopes}

From the fitted column densities, we obtain SiO/$^{29}$SiO $=4.51\pm0.33$, SiO/$^{30}$SiO $=4.15\pm1.06$, and $^{29}$SiO/$^{30}$SiO $=0.92\pm0.24$. The first two ratios are substantially lower than the corresponding solar-system isotopic ratios, $^{28}$Si/$^{29}$Si $\approx 19.7$ and $^{28}$Si/$^{30}$Si $\approx 29.8$ \citep{asplund2009}. These ratios are derived using the excitation temperatures obtained independently for each species, with the corresponding column densities summarized in Table \ref{tab:col-den}. To assess the effect of adopting a common excitation temperature, we additionally derived the column densities of SiO and its isotopologues assuming the same excitation temperature of 67 K  for all species. We obtain $N$(SiO) $\approx 2.5\times10^{14}$ cm$^{-2}$, $N$($^{29}$SiO) $\approx 6.2\times10^{13}$ cm$^{-2}$, $N$($^{30}$SiO) $\approx 4.8\times10^{13}$ cm$^{-2}$, and $N$(Si$^{18}$O) $\approx 4.2\times10^{12}$ cm$^{-2}$. The corresponding abundance ratios are SiO/$^{29}$SiO $\approx 4.03$, SiO/$^{30}$SiO $\approx 5.21$, and $^{29}$SiO/$^{30}$SiO  $\approx 1.29$. Thus, the derived Si isotopic ratios depend on the assumed excitation temperature, highlighting the importance of treating the excitation conditions consistently when comparing the isotopologues. 

The ratio between the two rare isotopologues, $^{29}$SiO/$^{30}$SiO, is less affected by optical-depth effects in the main $^{28}$SiO isotopologue and therefore provides a more direct comparison with previous measurements. \citet{Peng2013} measured $^{29}$Si/$^{30}$Si ratios in the range 0.95--1.55 for a sample of evolved stars and obtained a value of 1.06 for $\chi$~Cyg. \citet{Debeck2018} reported $^{29}$SiO/$^{30}$SiO$=1.58$ for their AGB-star sample, while values of approximately 1.3--1.4 have been found in several carbon-rich AGB stars \citep{Unnikrishnan2024}. Our value of $0.92-1.29$ lies at the lower end of these measurements but is consistent, within the uncertainties, with the earlier determination for $\chi$~Cyg. The low SiO/$^{29}$SiO and SiO/$^{30}$SiO ratios therefore do not necessarily imply strong enrichment of the rare silicon isotopes. In particular, optical-depth effects in the main SiO isotopologue, differences in excitation, and differences in the spatial extent of the emission may contribute to the low molecular column-density ratios. A more robust determination of the elemental silicon isotopic composition requires observations of multiple silicon-bearing species, together with a consistent treatment of their excitation and radiative transfer. 

\subsubsection{Oxygen isotopologue ratio}
\label{app:oxygen}

The fitted column densities of SiO and Si$^{18}$O yield
\begin{equation}
\frac{N({\rm SiO})}{N({\rm Si}^{18}{\rm O})}=43.2\pm5.0.
\end{equation}

We obtain the same ratio, $\sim 59.5$, by assuming an excitation temperature of $67\,\mathrm{K}$ to derive the column densities. If both species trace the same material under comparable excitation conditions, this ratio may provide a first-order constraint on $^{16}\mathrm{O}/^{18}\mathrm{O}$. The resulting value is substantially below the solar-system ratio of $\sim 500$ \citep{asplund2009} and below values commonly
reported for AGB stars. As in the case of silicon, observations of multiple species containing $^{18}$O isotopologues and their parent species are required to enable a more robust comparison with the solar value.

For comparison, $^{16}$O/$^{18}$O ratios of several hundred have been derived from CO, H$_2$O, and SiO isotopologues in evolved stars \citep[e.g.][]{Kahane1992,Decin2010,Khouri2014,Debeck2018}. Toward $\chi$~Cyg, \citet{Hoai2024} also reported a low Si$^{16}$O/Si$^{17}$O emission ratio, demonstrating that the SiO isotopologue emission in this source may be affected by complex excitation and radiative-transfer effects.

Our SiO/Si$^{18}$O ratio is based on a limited number of transitions and should therefore be interpreted cautiously. In particular, if the main SiO transition is optically thick, its column density may be underestimated, causing the inferred SiO/Si$^{18}$O ratio to underestimate the true elemental $^{16}$O/$^{18}$O ratio. Higher-angular-resolution observations of multiple transitions of the rare oxygen isotopologues are required before drawing conclusions about unusual oxygen-isotope enrichment in $\chi$~Cyg.

\subsubsection{Gas-phase sulfur chemistry}
\label{app:sulfur}

In AGB-star envelopes, CS, SiS, and SO are among the principal gas-phase sulfur-bearing molecules \citep{Danilovich2018,Massalkhi2020}. Toward $\chi$~Cyg, we derive
\begin{equation}
N({\rm SiS})=(8.67\pm0.26)\times10^{12}~{\rm cm^{-2}}
\end{equation}
and
\begin{equation}
N({\rm CS})=(5.81\pm0.77)\times10^{13}~{\rm cm^{-2}}.
\end{equation}
These values are below the column-density ranges reported for many AGB stars in multi-transition studies \citep{Danilovich2018}.

For $\chi$~Cyg specifically, \citet{danilovich2025} derived column densities of approximately $1.5\times10^{15}$~cm$^{-2}$ for SiS and $5.7\times10^{14}$~cm$^{-2}$ for CS using multiple transitions. The lower values obtained here may reflect the limited number of transitions available in our spectral coverage, together with differences in angular resolution, adopted emitting-region size, excitation treatment, and beam dilution. The present CS and SiS column densities should therefore be regarded as approximate beam-averaged estimates rather than precise measurements of their total circumstellar abundances.

We also derive a column-density ratio
\begin{equation}
\frac{N({\rm SiS})}{N({\rm SiO})}=0.0449\pm0.0032.
\end{equation}
This ratio provides an additional observational constraint on the relative gas-phase abundances of silicon- and sulfur-bearing molecules in the S-type envelope of $\chi$~Cyg.

\subsubsection{Phosphorus chemistry: the PN/PO ratio}
\label{app:phosphorus}

The relative abundances of PN and PO are sensitive to the chemical conditions in circumstellar envelopes and have been used to investigate phosphorus chemistry in evolved stars. Toward $\chi$~Cyg, we derive
\begin{equation}
\frac{N({\rm PN})}{N({\rm PO})}=
\frac{1.20\times10^{12}}
{6.41\times10^{12}}
=0.19\pm0.06.
\end{equation}

This ratio is similar to values reported for several oxygen-rich AGB stars, including IK~Tau, TX~Cam, and R~Cas \citep{Ziurys2018}. Using the same beam-averaged H$_2$ column density adopted throughout this work, we obtain fractional abundances of
\begin{equation}
X({\rm PO})=(1.14\pm0.34)\times10^{-8}
\end{equation}
and
\begin{equation}
X({\rm PN})=(2.14\pm0.27)\times10^{-9}.
\end{equation}
The derived PN/PO ratio therefore indicates that PO is the more abundant of the two detected phosphorus-bearing molecules in the beam-averaged gas toward $\chi$~Cyg.

Comparison with chemical-equilibrium calculations for S-type AGB envelopes \citep{Agundez2020} suggests that the PN abundance is closer to theoretical expectations than the PO abundance. However, because both estimates depend on the assumed H$_2$ column density and emitting-region size, detailed chemical modelling and spatially resolved observations would be required for a quantitative comparison.

\end{document}